\documentclass[aps,prd,nofootinbib,eqsecnum,10pt,superscriptaddress]{revtex4-2}
\usepackage{graphicx}
\usepackage{amsfonts}
\usepackage{amsmath,amsthm,amssymb}
\usepackage{bm}
\usepackage{here}
\usepackage{xcolor}
\usepackage{subcaption}
\usepackage{caption}
\allowdisplaybreaks[1]

\usepackage{dcolumn}
\usepackage{hyperref}

\begin{document}

\newcommand{\be}{\begin{equation}}
\newcommand{\ee}{\end{equation}}
\newcommand{\ba}{\begin{eqnarray}}
\newcommand{\ea}{\end{eqnarray}}
\newcommand{\D}{\partial}
\newcommand{\etal}{{\it et al.}}
\newcommand{\Mpl}{M_{\rm pl}}
\newcommand{\rk}[1]{\textcolor{red}{#1}}
\newcommand{\mk}[1]{{\color{blue}#1}}
\long\def\sn#1{{\color{orange}#1}}

\title{Stability of dyonic hairy black holes in \texorpdfstring{$U(1)$}{U(1)} gauge-invariant scalar-vector-tensor theories with cubic and quartic interactions
}

\author{Shunta Nishimura}
\affiliation{Department of Physics, Faculty of Science,
Tokyo University of Science,
1-3 Kagurazaka, Shinjuku-ku, Tokyo 162-8601, Japan}

\author{Masaki Kitagawa}
\affiliation{Department of Physics, Faculty of Science,
Tokyo University of Science,
1-3 Kagurazaka, Shinjuku-ku, Tokyo 162-8601, Japan}

\author{Naoki Tsukamoto}
\affiliation{Department of Physics, Faculty of Science,
Tokyo University of Science,
1-3 Kagurazaka, Shinjuku-ku, Tokyo 162-8601, Japan}

\author{Ryotaro Kase}
\affiliation{Department of Physics, Faculty of Science,
Tokyo University of Science,
1-3 Kagurazaka, Shinjuku-ku, Tokyo 162-8601, Japan}
\affiliation{Research Center for Space System Innovation,
Research Institute for Science and Technology,
Tokyo University of Science,
2641 Yamazaki, Noda-shi, Chiba 278-8510, Japan}

\date{\today}

\begin{abstract}
We investigate the linear stability of static and spherically symmetric dyonic hairy black holes in $U(1)$ gauge-invariant scalar-vector-tensor theories including quadratic, cubic, and quartic interactions. 
We restrict the quartic couplings to those yielding second-order covariant field equations and retain the mixing between odd- and even-parity perturbations in the quadratic action. 
For the five propagating modes in the $\ell\geq2$ sector, we derive the no-ghost and high-frequency radial and angular Laplacian stability conditions. 
The no-ghost conditions ensure positive squared radial propagation speeds for the tensor- and vector-type modes, leaving one independent radial stability condition for the scalar-type mode.
When the leading-order kinetic terms in the large-$\ell$ expansion vanish along a radially varying direction, radial-derivative contributions can enter the leading-order angular dispersion relation and modify one of the five angular Laplacian stability conditions.
We apply these general results to two shift-symmetric cubic models dubbed $f_3$-Ia and $g_3$-Ia. 
For the $f_3$-Ia solution, all local stability conditions are automatically satisfied near the horizon in the electrically dominated case, whereas in the magnetically dominated case they impose an upper bound on the magnitude of the cubic coupling. 
Numerical results show that a magnetically dominated solution with a nonzero cubic coupling satisfying this bound obeys all local stability conditions throughout the examined exterior region.
We also show analytically that the regular $g_3$-Ia branch exhibits a scalar ghost somewhere outside the horizon for any nonzero cubic coupling, even arbitrarily close to the dyonic Reissner--Nordstr\"om limit. 
\end{abstract}

\maketitle

%%%%%%%%%%%%%%%%%%%%%%%%%%%%%
\section{Introduction}
\label{introsec}
%%%%%%%%%%%%%%%%%%%%%%%%%%%%%

General relativity (GR) is the standard theory of gravity and has passed precision tests in the Solar System and tests based on observations of binary pulsars~\cite{Will:2014kxa}. 
Within GR, the $\Lambda$-CDM model accounts for the late-time acceleration of the Universe through a positive cosmological constant, while the physical origin of the cosmological constant and the smallness of its observationally inferred value remain open questions~\cite{Peebles:2002gy,Copeland:2006wr}. 
To investigate the origin of cosmic acceleration, theories in which the metric is coupled to scalar or vector fields have been widely explored as alternatives to $\Lambda$-CDM~\cite{Clifton:2011jh,Kase:2018aps,observations:2022mik}. 
Requiring second-order field equations is one way to avoid Ostrogradsky instabilities. 
Examples include Horndeski's scalar-tensor theory~\cite{Horndeski:1974wa} and his $U(1)$ gauge-invariant vector-tensor theory, in which the vector field strength couples nonminimally to spacetime curvature~\cite{Horndeski:1976gi}. 
In some modified gravity models, screening mechanisms can suppress fifth forces in local regions where the weak-field approximation is valid. 
In the chameleon mechanism, the effective mass of the scalar field depends on the ambient matter density~\cite{Khoury:2003aq}. 
This mechanism also operates in specific $f(R)$ models~\cite{Hu:2007nk,Brax:2008hh}. 
The Vainshtein mechanism suppresses fifth forces through nonlinear derivative interactions~\cite{Vainshtein:1972sx}. 
Vainshtein screening has been studied extensively in Horndeski theories~\cite{DeFelice:2011th,Kimura:2011dc,Kase:2013uja,Taniguchi:2022djn}. 
On the other hand, the detection of gravitational waves~\cite{LIGOScientific:2016aoc} has expanded the range of tests of gravity in the strong-field regime. 
The strong gravitational field around a black hole (BH) provides a setting for studying how couplings between the metric and other fields affect the spacetime geometry and the dynamics of perturbations~\cite{Barack:2018yly}. 
One question is whether additional fields can have nontrivial profiles outside the event horizon~\cite{Tattersall:2018map}. 

For BHs carrying electric or magnetic charge, four-dimensional Einstein--Maxwell theory provides a starting point for addressing this question. 
Under the assumptions of the uniqueness theorem, the exterior of a stationary, asymptotically flat electrovacuum BH is described by the Kerr--Newman family, which is characterized by its mass, angular momentum, and electric/magnetic charges~\cite{Mazur:1982db,Chrusciel:2012jk}. 
The static and spherically symmetric case of this family with both electric and magnetic charges is the dyonic Reissner--Nordstr\"{o}m solution~\cite{Israel:1967za,Pereniguez:2023wxf}. 
If the theory is extended to include a scalar degree of freedom with a scalar-vector coupling, the electromagnetic field can source the scalar and give rise to BH solutions with a radially varying scalar profile~\cite{Gibbons:1987ps,Garfinkle:1990qj}. 
Here, we refer to such a nontrivial scalar profile outside the event horizon as scalar hair~\cite{Herdeiro:2015waa}. 

Einstein--Maxwell--dilaton theory provides a representative example in which a coupling to the electromagnetic field gives rise to scalar hair. 
The dilaton is a scalar degree of freedom that couples to the electromagnetic invariant $F_{\mu\nu}F^{\mu\nu}$. 
This theory admits BH solutions with both electric and magnetic charges and dilaton hair~\cite{Gibbons:1987ps,Cheng:1993wp,Monni:1995vu}. 
Dyonic BHs with scalar hair generated by scalarization have also been constructed in more general Einstein--Maxwell--scalar models~\cite{Astefanesei:2019pfq}. 
In a static and spherically symmetric spacetime, the electromagnetic pseudoscalar invariant $F_{\mu\nu}\tilde F^{\mu\nu}$ is proportional to the product of the radial electric and magnetic fields. 
An axion-like scalar coupled to this invariant can therefore acquire a nontrivial profile sourced by the electromagnetic field in a dyonic configuration~\cite{Campbell:1991rz}. 
Static dyonic BH solutions with axion-like scalar hair outside the event horizon have been constructed in theories with this type of coupling~\cite{Lee:1991jw,Fernandes:2019kmh}. 

$U(1)$ gauge-invariant scalar-vector-tensor (SVT) theories provide a framework for describing interactions among a scalar field, a vector field, and the metric~\cite{Heisenberg:2018acv}. 
The lowest-order interaction sector $\mathcal{L}^{2}_{\mathrm{SVT}}$ is described by $f_2(\phi,X,F,\tilde F,Y)$, which incorporates the dilaton-like and axion-like couplings discussed above through its dependence on $F$ and $\tilde F$, respectively. 
The cubic and quartic sectors introduce couplings between the electromagnetic field and second derivatives of the scalar field, and the quartic sector also couples the electromagnetic field to spacetime curvature. 
On purely electric backgrounds, Heisenberg and Tsujikawa constructed static and spherically symmetric BH solutions with scalar hair supported by a cubic scalar-vector coupling and obtained similar solutions in models that also include quartic interactions~\cite{Heisenberg:2018vti}. 
For purely electric backgrounds in theories with these interactions, the no-ghost conditions and the conditions for the absence of high-frequency radial and angular Laplacian instabilities were derived for odd-parity perturbations~\cite{Heisenberg:2018mgr}. 
The corresponding stability conditions for even-parity perturbations were obtained in Ref.~\cite{Zhang:2024cbw}. 

Extending these stability analyses to dyonic BHs requires accounting for the coupling between odd- and even-parity perturbations induced by the magnetic charge. 
This coupling also occurs in Einstein--Maxwell theory~\cite{Pereniguez:2023wxf}. 
In SVT theories, parity-violating interactions in $f_2$ can mix the two parity sectors even on a purely electric background. 
On a purely electric background, $\tilde F$ vanishes at zeroth order and receives a first-order contribution from odd-parity vector perturbations~\cite{Zhang:2024cbw}. 
For instance, an axion-like coupling proportional to $\phi\tilde F$ gives a nonzero $f_{2,\phi\tilde F}$ and couples the odd-parity vector perturbation to both the even-parity scalar and vector perturbations~\cite{Taniguchi:2025bmc}. 

Static and spherically symmetric dyonic hairy BH solutions were constructed in theories restricted to the lowest-order SVT sector $\mathcal{L}^{2}_{\mathrm{SVT}}$, including models with derivative couplings of the scalar field~\cite{Taniguchi:2024ear}. 
In this class of theories, the no-ghost conditions and the high-frequency radial and angular Laplacian stability conditions for the five propagating degrees of freedom were derived from the quadratic action including the mixing between odd- and even-parity perturbations~\cite{Taniguchi:2025bmc}. 
Dyonic background solutions were subsequently constructed in models with interactions from the cubic SVT sector $\mathcal{L}^{3}_{\mathrm{SVT}}$ or the quartic SVT sector $\mathcal{L}^{4}_{\mathrm{SVT}}$~\cite{Kitagawa:2026tcl}. 
While the cubic interaction associated with $\tilde f_3$ vanishes identically on static and spherically symmetric purely electric backgrounds, it enters the background equations when the magnetic charge is present, giving rise to new BH solutions with scalar hair supported by the magnetic charge. 

In this paper, we investigate the linear stability of dyonic hairy BHs in SVT theories with cubic and quartic interactions, accounting for the mixing between odd- and even-parity perturbations. 
We consider static and spherically symmetric backgrounds with a scalar field that depends only on the radial coordinate. 
Since quartic SVT interactions can generate third derivatives in the metric and scalar-field equations, we impose a condition on the quartic sector that cancels these terms in the covariant field equations~\cite{Kitagawa:2026tcl}, so that both the background and its linear perturbations are governed by second-order equations. 

We present the theory and the background equations in Sec.~\ref{backsec} and derive the quadratic action for perturbations in Sec.~\ref{pertsec}. 
In Sec.~\ref{stabsec}, we eliminate the nondynamical perturbation variables from the quadratic action and derive the no-ghost conditions and the high-frequency radial and angular Laplacian stability conditions for the five propagating degrees of freedom with $\ell\geq2$. 
For angular propagation, the degeneracy of the leading-order kinetic terms in the large-$\ell$ expansion requires particular care.
We choose a perturbation basis containing a direction along which these terms vanish and show in Appendix~\ref{app:angulareikonal} that the radial variation of this direction can generate additional contributions to the leading-order angular dispersion relation.
Once the no-ghost conditions are imposed, the only independent radial stability condition is the one for the scalar-type mode, and the dipole and monopole sectors introduce no additional no-ghost or radial stability conditions. 
In Sec.~\ref{appsec}, we apply these conditions to the $f_3$-Ia and $g_3$-Ia solutions constructed for shift-symmetric cubic SVT theories in Ref.~\cite{Kitagawa:2026tcl}. 
For the $f_3$-Ia solution, we show that all local stability conditions are automatically satisfied near the horizon in the electrically dominated case, whereas in the magnetically dominated case they impose an upper bound on the magnitude of the cubic coupling. 
We numerically show that all local stability conditions for a magnetically dominated solution with a nonzero cubic coupling obeying this bound are satisfied throughout the exterior region examined. 
By contrast, on the regular $g_3$-Ia branch considered here, we show that the scalar no-ghost condition is necessarily violated somewhere outside the horizon for any nonzero cubic coupling. 
We present our conclusions in Sec.~\ref{concsec}. 

Throughout this paper, we use geometrized units, setting the speed of light and Newton’s constant to unity ($c=G=1$), unless otherwise specified.
%%%%%%%%%%%%%%%%%%%%%%%%%%%%%%
\section{\texorpdfstring{$U(1)$}{U(1)} gauge-invariant scalar-vector-tensor theories and dyonic backgrounds}
\label{backsec}
%%%%%%%%%%%%%%%%%%%%%%%%%%%%%%

We consider the $U(1)$ gauge-invariant scalar-vector-tensor theories described by the action 
\be
S=\int \mathrm{d}^4x\sqrt{-g}\left(\frac{\Mpl^2}{2}R+\sum_{i=2}^{4}{\cal L}_{\rm SVT}^{i}\right)\,, 
\label{action}
\ee
where $g$ is the determinant of the metric tensor $g_{\mu\nu}$, $R$ is the Ricci scalar, and $\Mpl=(8\pi G)^{-1/2}$ is the reduced Planck mass, with $G$ denoting Newton's constant. 
Following Ref.~\cite{Heisenberg:2018acv}, we write the three SVT Lagrangians as  
\begin{align}
{\cal L}_{\rm SVT}^{2}&=f_2(\phi,X,F,\tilde F,Y)\,,\qquad
{\cal L}_{\rm SVT}^{3}={\cal M}_3^{\mu\nu}\nabla_\mu\nabla_\nu\phi\,,
\notag\\
{\cal L}_{\rm SVT}^{4}&={\cal M}_4^{\mu\nu\alpha\beta}
\nabla_\mu\nabla_\alpha\phi\nabla_\nu\nabla_\beta\phi
+f_4(\phi,X)L^{\mu\nu\alpha\beta}F_{\mu\nu}F_{\alpha\beta}\,.
\label{SVTLagrangians}
\end{align}
Here, we denote the scalar and vector fields by $\phi$ and $A_\mu$, respectively. 
The covariant derivative associated with $g_{\mu\nu}$ is denoted by $\nabla_\mu$. 
The quadratic interaction function $f_2$ depends on the scalar field $\phi$ and the quantities 
\be
X=-\frac12\nabla_\mu\phi\nabla^\mu\phi\,,\qquad
F=-\frac14F_{\mu\nu}F^{\mu\nu}\,,\qquad
\tilde F=-\frac14F_{\mu\nu}\tilde F^{\mu\nu}\,,\qquad
Y=\nabla^\mu\phi\nabla_\nu\phi F_{\mu\alpha}F^{\nu\alpha}\,,
\label{invariants}
\ee
where the field strength and its Hodge dual are given by 
\be
F_{\mu\nu}=\nabla_\mu A_\nu-\nabla_\nu A_\mu\,,\qquad
\tilde F^{\mu\nu}=\frac12{\cal E}^{\mu\nu\alpha\beta}F_{\alpha\beta}\,,
\label{fieldstrength}
\ee
and ${\cal E}^{\mu\nu\alpha\beta}$ is the antisymmetric Levi--Civita tensor normalized as ${\cal E}^{\mu\nu\alpha\beta}{\cal E}_{\mu\nu\alpha\beta}=-4!$. 
The tensors entering Eq.~\eqref{SVTLagrangians} are 
\begin{align}
{\cal M}_3^{\mu\nu}
&=\left[f_3(\phi,X)g_{\rho\sigma}
+\tilde f_3(\phi,X)\nabla_\rho\phi\nabla_\sigma\phi\right]
\tilde F^{\mu\rho}\tilde F^{\nu\sigma}\,,
\notag\\
{\cal M}_4^{\mu\nu\alpha\beta}
&=\left[\frac12f_{4,X}(\phi,X)+\tilde f_4(\phi)\right]
\tilde F^{\mu\nu}\tilde F^{\alpha\beta}\,,\qquad
L^{\mu\nu\alpha\beta}
=\frac14{\cal E}^{\mu\nu\rho\sigma}
{\cal E}^{\alpha\beta\gamma\delta}R_{\rho\sigma\gamma\delta}\,.
\label{SVTtensors}
\end{align}
The pairs $(f_3,\tilde f_3)$ and $(f_4,\tilde f_4)$ specify the cubic and quartic interactions, respectively. 
$L^{\mu\nu\alpha\beta}$ is the double dual of the Riemann tensor. 
A comma in a subscript denotes a partial derivative with respect to the indicated argument, e.g., $f_{4,X}=\partial f_4/\partial X$ and $f_{4,\phi X}=\partial^2f_4/(\partial\phi\partial X)$. 

Varying the covariant action with the quartic SVT interactions in Eq.~\eqref{SVTLagrangians} generally yields third derivatives of the scalar field in the metric equations and third derivatives of the metric in the scalar-field equation through covariant derivatives of the curvature tensors. 
These terms are proportional to the common factor $2\tilde f_4-3f_{4,X}$, so the field equations are second order when the following condition is imposed~\cite{Kitagawa:2026tcl} 
\begin{equation}
\tilde f_4=\frac{3}{2}f_{4,X}\,.
\label{f4condition}
\end{equation}
We impose Eq.~\eqref{f4condition} as an identity between the coupling functions throughout this work\footnote{Gorji et al. pointed out that the term proportional to $\tilde f_4$ generates higher derivatives in the metric equations~\cite{Gorji:2025lqr}. 
In the part of their classification that overlaps with the quartic sector considered here, $f_{4,X}=0$, and the second-order condition~\eqref{f4condition} reduces to $\tilde f_4=0$. 
The second-order SVT theories constructed by Mironov et al. contain the corresponding curvature coupling and a term quadratic in the second derivatives of the scalar field, with a coefficient relation that agrees with Eq.~\eqref{f4condition} once the conventions are matched~\cite{Mironov:2025dzz}. 
On static and spherically symmetric purely electric backgrounds, the third-derivative terms cancel in the background equations independently of the condition~\eqref{f4condition}~\cite{Heisenberg:2018vti,Kitagawa:2026tcl}.}. 
Since $\tilde f_4$ depends only on $\phi$, $f_4$ is at most linear in $X$, which gives $f_{4,XX}=f_{4,\phi XX}=0$. 

We consider static and spherically symmetric dyonic BH backgrounds in the second-order class defined by Eq.~\eqref{f4condition}. 
The line element is given by 
\be
\mathrm{d}s^2=-f(r)\mathrm{d}t^2+\frac{\mathrm{d}r^2}{h(r)}
+r^2(\mathrm{d}\theta^2+\sin^2\theta\,\mathrm{d}\varphi^2)\,,
\label{metricback}
\ee
where $r$ is the areal radius. 
The metric functions $f$ and $h$ depend only on $r$. 
Hereafter, we denote the radius of the event horizon by $r_h$. 
The metric functions satisfy the following conditions at the horizon and in the static exterior 
\be
f(r_h)=h(r_h)=0\,,\qquad 
f(r)>0\,,\qquad 
h(r)>0\qquad (r>r_h)\,.
\label{horizon}
\ee

Following Refs.~\cite{Taniguchi:2024ear,Taniguchi:2025bmc,Kitagawa:2026tcl}, we take the scalar and vector fields to be

\be
\phi=\phi(r)\,,\qquad 
A_\mu=(A_0(r),0,0,-P\cos\theta)\,,
\label{fieldback}
\ee
where $P$ is the magnetic charge. 
The electric field is encoded in $A_0'(r)$ and the magnetic field is specified by $F_{\theta\varphi}=P\sin\theta$. 
Here a prime denotes differentiation with respect to $r$. 
Although the vector potential depends explicitly on $\theta$, its field strength and scalar invariants are compatible with spherical symmetry.
Indeed, on the background given by Eqs.~\eqref{metricback} and \eqref{fieldback}, the scalar invariants reduce to 
\be
X=-\frac{h\phi'^2}{2}\,,\qquad
F=\frac{hA_0'^2}{2f}-\frac{P^2}{2r^4}\,,\qquad
\tilde F=-\frac{PA_0'}{r^2}\sqrt{\frac{h}{f}}\,,\qquad
Y=-\frac{h^2\phi'^2A_0'^2}{f}\,.
\label{backinvariants}
\ee
Here, the sign of $\tilde F$ in Eq.~\eqref{backinvariants} follows from the choice of orientation ${\cal E}_{tr\theta\varphi}=+\sqrt{-g}$. 
For $P=0$, these expressions reduce to $\tilde F=0$ and $Y=4XF$~\cite{Heisenberg:2017hwb,Kase:2017egk,Zhang:2024cbw}, 
while on a dyonic background, $\tilde F$ is generally nonzero and $Y=4XF+2XP^2/r^4$. 
These relations do not generally hold in the presence of perturbations, and the dependence of $f_2$ on $\tilde F$ and $Y$ can affect the dynamics of perturbations~\cite{Zhang:2024cbw}. 
We therefore retain the full functional dependence of $f_2$. 
In the following, the coupling functions and their derivatives are evaluated on these background invariants. 
 
The $tt$ and $rr$ components of the background metric equations respectively give
\begin{align}
{\cal E}_{00}\equiv{}&
\Mpl^2f(1-h-rh')
+r^2\left(ff_2-hA_0'^2f_{2,F}
+2h^2A_0'^2\phi'^2f_{2,Y}\right)+\sqrt{fh}\,PA_0'f_{2,\tilde F}
\notag\\
&+2hA_0'^2\left[
-hr\phi'f_3+2(h-1)f_4-2h^2\phi'^2f_{4,X}
\right]
+\frac{P^2f}{2r^4}\Bigg\{
hr\phi'\left[
-4f_3+2r\phi'f_{3,\phi}
-r(h\phi'^2)'f_{3,X}
\right]
\notag\\
&
+2r^4\sqrt h
\left(\frac{h^{3/2}\phi'^3}{r^2}\right)'\tilde f_3
+h^2r^2\phi'^3
\left[
2\phi'\tilde f_{3,\phi}
-(h\phi'^2)'\tilde f_{3,X}
\right]
-8(rh'-6h)f_4
\notag\\
&
+8r^6\sqrt h
\left(\frac{\sqrt h\,\phi'}{r^4}\right)'f_{4,\phi}
+8hr^2\phi'^2f_{4,\phi\phi}
+4hr(h\phi'^2)'
(2f_{4,X}-r\phi'f_{4,\phi X})
\Bigg\}=0\,,
\label{E00back}\\
{\cal E}_{11}\equiv{}&
\Mpl^2\left[f(1-h)-hrf'\right]
+r^2\left(
ff_2+fh\phi'^2f_{2,X}
-hA_0'^2f_{2,F}+4h^2A_0'^2\phi'^2f_{2,Y}
\right)
\notag\\
&+\sqrt{fh}\,PA_0'f_{2,\tilde F}
+2hA_0'^2\left[
-3hr\phi'f_3+rh^2\phi'^3f_{3,X}
+2(3h-1)f_4-2h(6h-1)\phi'^2f_{4,X}
\right]
\notag\\
&-\frac{P^2h}{r^3}\Bigg[
f\phi'(-2f_3+r\phi'f_{3,\phi})
+\frac12hf'r\phi'^3
(f_{3,X}-3\tilde f_3+h\phi'^2\tilde f_{3,X})
\notag\\
&
+2f'(2f_4-r\phi'f_{4,\phi})
-2hf'\phi'^2(2f_{4,X}-r\phi'f_{4,\phi X})
\Bigg]=0\,.
\label{E11back}
\end{align}
The equations for the vector and scalar fields are 
\begin{align}
&{\cal E}_A\equiv J_A'=0\,,
\label{EAback} \\
&{\cal E}_\phi\equiv J_\phi'-P_\phi=0\,,
\label{Ephiback}
\end{align}
respectively, where $J_A$ and $J_\phi$ are the radial currents associated with the vector and scalar fields, and $P_\phi$ is the scalar source term. 
Their explicit expressions are 
\begin{align}
J_A={}&
\sqrt{\frac{h}{f}}\,A_0'
\Big[
r^2f_{2,F}-2hr^2\phi'^2f_{2,Y}+4hr\phi'f_3
-8(h-1)f_4+8h^2\phi'^2f_{4,X}
\Big]-Pf_{2,\tilde F}\,,
\label{JA}\\
J_\phi={}&
\sqrt{\frac{h}{f}}\Bigg[
-fr^2\phi'f_{2,X}
+2hrA_0'^2(f_3-r\phi'f_{2,Y}-h\phi'^2f_{3,X})
+4h(3h-1)A_0'^2\phi'f_{4,X}
\notag\\
&
+\frac{P^2}{r^2}\Bigg\{
-\frac{2f}{r}f_3+f\phi'f_{3,\phi}
+\frac12hf'\phi'^2
(f_{3,X}-3\tilde f_3+h\phi'^2\tilde f_{3,X})
-\frac{2hf'\phi'}{r}
(2f_{4,X}-r\phi'f_{4,\phi X})
\Bigg\}
\Bigg]\,,
\label{Jphi}\\
P_\phi={}&
\frac{P^2}{r^2}\Bigg[
-(\sqrt{fh}\,\phi')'f_{3,\phi}
-\frac{h^{3/2}f'\phi'^3}{2\sqrt f}\tilde f_{3,\phi}
+2\left(f'\sqrt{\frac{h}{f}}\right)'f_{4,\phi}
-f'\sqrt{\frac{h}{f}}\,
(h\phi'^2)'f_{4,\phi X}
\Bigg]
\notag\\
&+r^2\sqrt{\frac{f}{h}}f_{2,\phi}
+\sqrt{\frac{h}{f}}\,A_0'^2
\left[
2hr\phi'f_{3,\phi}
-4(h-1)f_{4,\phi}
+4h^2\phi'^2f_{4,\phi X}
\right]\,.
\label{Pphi}
\end{align}
The $U(1)$ gauge invariance ensures that $A_0$ enters the background action only through $A_0'$, so the radial current $J_A$ is conserved by Eq.~\eqref{EAback}. 
When the coupling functions are independent of $\phi$, the action is invariant under constant shifts of $\phi$. 
In this case, $P_\phi=0$, and Eq.~\eqref{Ephiback} implies that the scalar current $J_\phi$ is conserved. 
All background contributions from the coupling $\tilde f_3$ are proportional to $P^2$ and therefore vanish in the purely electric limit~\cite{Kitagawa:2026tcl}.

%%%%%%%%%%%%%%%%%%%%%%%%%%%%%%
\section{Perturbations and second-order action}
\label{pertsec}
%%%%%%%%%%%%%%%%%%%%%%%%%%%%%%

In this section, we introduce linear perturbations on the static and spherically symmetric background given by Eqs.~\eqref{metricback} and \eqref{fieldback}, and expand the action~\eqref{action} up to second order in perturbations. 

%%%%%%%%%%%%%%
\subsection{Perturbations and spherical-harmonic decomposition}
\label{pertdecompsec}
%%%%%%%%%%%%%%

We expand the perturbations in scalar spherical harmonics $Y_{\ell m}(\theta,\varphi)$ and the associated vector and tensor harmonics~\cite{Regge:1957td,Zerilli:1970se,Moncrief:1974gw,Moncrief:1974ng,Moncrief:1975sb}. 
Here $\ell$ is the multipole number and $m$ is the azimuthal number. 
Rotations leave the background field strength invariant and change the background vector potential at most by a $U(1)$ gauge transformation. 
The spherical symmetry of the physical background ensures that the linear perturbation equations separate by $\ell$ and have the same form for all $m$ at fixed $\ell$. 
We can therefore set $m=0$ without loss of generality and write $Y_\ell(\theta)=Y_{\ell0}(\theta,\varphi)$~\cite{Regge:1957td,deRham:2020ejn}. 

The full metric is $g_{\mu\nu}=\bar g_{\mu\nu}+\sum_\ell\delta g_{\mu\nu}^{(\ell)}$. 
Hereafter, an overbar denotes a background quantity. 
For each multipole $\ell$, the potentially nonvanishing components of the metric perturbation are parametrized as \cite{Kodama:2003kk,Zerilli:1974ai,Kobayashi:2012kh,DeFelice:2011ka,Motohashi:2011pw,Kase:2014baa}
\begin{align}
\delta g_{tt}^{(\ell)}&=fH_0(t,r)Y_\ell \,,\qquad 
\delta g_{tr}^{(\ell)}=\delta g_{rt}^{(\ell)}=H_1(t,r)Y_\ell \,,\qquad 
\delta g_{rr}^{(\ell)}=\frac{H_2(t,r)}{h}Y_\ell \,,\nonumber\\
\delta g_{t\theta}^{(\ell)}&=\delta g_{\theta t}^{(\ell)}=h_0(t,r)Y_{\ell ,\theta}\,,\qquad 
\delta g_{r\theta}^{(\ell)}=\delta g_{\theta r}^{(\ell)}=h_1(t,r)Y_{\ell,\theta}\,,\qquad 
\delta g_{t\varphi}^{(\ell)}=\delta g_{\varphi t}^{(\ell)}=-Q(t,r)\sin\theta\,Y_{\ell ,\theta} \,,\nonumber\\
\delta g_{r\varphi}^{(\ell)}&=\delta g_{\varphi r}^{(\ell)}=-W(t,r)\sin\theta\,Y_{\ell,\theta}\,,\qquad 
\delta g_{\theta\theta}^{(\ell)}=r^2[K(t,r)Y_\ell+G(t,r)Y_{\ell,\theta\theta}]\,,\nonumber\\
\delta g_{\theta\varphi}^{(\ell)}&=\delta g_{\varphi\theta}^{(\ell)}=\frac{U(t,r)}{2}(\cos\theta\,Y_{\ell,\theta}-\sin\theta\,Y_{\ell,\theta\theta})\,,\qquad 
\delta g_{\varphi\varphi}^{(\ell)}=r^2K(t,r)\sin^2\theta\,Y_\ell+r^2G(t,r)\sin\theta\cos\theta\,Y_{\ell,\theta}\,.
\label{metricpert}
\end{align}
Here $Y_{\ell,\theta}=\partial_\theta Y_\ell$ and $Y_{\ell,\theta\theta}=\partial_\theta^2Y_\ell$. 
Under $(\theta,\varphi)\to(\pi-\theta,\varphi+\pi)$, the harmonics multiplying $Q$, $W$, and $U$ have parity $(-1)^{\ell+1}$ and belong to the odd-parity sector. 
The harmonics multiplying the remaining metric amplitudes have parity $(-1)^\ell$ and belong to the even-parity sector~\cite{Zerilli:1970wzz}. 

The scalar and vector fields are perturbed according to
\be
\phi=\bar\phi(r)+\sum_\ell\delta\phi(t,r)Y_\ell(\theta)\,,\qquad 
A_\mu=\bar A_\mu+\sum_\ell\delta A_\mu^{(\ell)}\,,
\label{fieldpert}
\ee
where the vector components are 
\be
\delta A_t^{(\ell)}=\delta A_0(t,r)Y_\ell\,,\qquad 
\delta A_r^{(\ell)}=\delta A_1(t,r)Y_\ell\,,\qquad
\delta A_\theta^{(\ell)}=\delta A_2(t,r)Y_{\ell,\theta}\,,\qquad
\delta A_\varphi^{(\ell)}=-\delta A(t,r)\sin\theta\,Y_{\ell,\theta}\,.
\label{vectorpert}
\ee
The amplitude $\delta A$ belongs to the odd-parity sector, and $\delta\phi$, $\delta A_0$, $\delta A_1$, and $\delta A_2$ belong to the even-parity sector~\cite{Kase:2021mix,Kase:2018voo,Kase:2018owh}.
All perturbation amplitudes depend on $t$ and $r$, with the multipole label $\ell$ left implicit. 
We omit their arguments in the following. 

We next consider the infinitesimal coordinate transformation $x^\mu\to\tilde x^\mu=x^\mu+\xi^\mu$ with $\xi^\mu=\sum_\ell\xi^\mu_{(\ell)}$. 
The covariant components $\xi_\mu^{(\ell)}\equiv\bar g_{\mu\nu}\xi^\nu_{(\ell)}$ of each mode are 
\be
\xi_t^{(\ell)}={\cal T}(t,r)Y_\ell\,,\qquad 
\xi_r^{(\ell)}={\cal R}(t,r)Y_\ell\,,\qquad
\xi_\theta^{(\ell)}=\Theta(t,r)Y_{\ell,\theta}\,,\qquad
\xi_\varphi^{(\ell)}=-\Lambda(t,r)\sin\theta\,Y_{\ell,\theta}\,.
\label{coordgauge}
\ee
The odd-parity metric perturbations transform as 
\be
\widetilde Q=Q-\dot\Lambda\,,\qquad 
\widetilde W=W-\Lambda'+\frac{2}{r}\Lambda\,,\qquad 
\widetilde U=U-2\Lambda\,,
\label{oddgaugetrans}
\ee
where a tilde denotes a transformed amplitude and a dot denotes differentiation with respect to $t$. 
The even-parity metric and scalar perturbations transform as
\begin{align}
\widetilde H_0&=H_0-\frac{2}{f}\dot{\cal T}+\frac{f'h}{f}{\cal R}\,,\qquad 
\widetilde H_1=H_1-\dot{\cal R}-{\cal T}'+\frac{f'}{f}{\cal T}\,,\qquad 
\widetilde H_2=H_2-2h{\cal R}'-h'{\cal R}\,,\notag\\
\widetilde h_0&=h_0-{\cal T}-\dot\Theta\,,\qquad 
\widetilde h_1=h_1-{\cal R}-\Theta'+\frac{2}{r}\Theta\,,\qquad 
\widetilde K=K-\frac{2h}{r}{\cal R}\,,\qquad 
\widetilde G=G-\frac{2}{r^2}\Theta\,,\notag\\
\widetilde{\delta\phi}&=\delta\phi-h\phi'{\cal R}\,.
\label{evengaugetrans}
\end{align}
In the angular patch used in Eq.~\eqref{fieldback}, the background gauge potential has the magnetic part $\bar A^{(M)}=-P\cos\theta\,d\varphi$. 
Under a coordinate transformation combined with a $U(1)$ gauge transformation, the vector perturbation transforms as
\be
\delta A_\mu\to\widetilde{\delta A}_\mu=\delta A_\mu-({\cal L}_\xi\bar A)_\mu+\partial_\mu\widehat\alpha\,.
\label{U1gauge}
\ee
The magnetic contribution to the vector transformation is $-({\cal L}_\xi\bar A^{(M)})_\mu=-\xi^\nu\bar F^{(M)}_{\nu\mu}-\partial_\mu(\xi^\nu\bar A^{(M)}_\nu)$, where $\bar F^{(M)}_{\nu\mu}$ is the field strength associated with $\bar A^{(M)}$. 
The total gradient can introduce components at other multipoles, which can be canceled by a $U(1)$ gauge transformation~\cite{Capuano:2026xsm}. 
For the multipole under consideration, we cancel the full magnetic gradient by choosing $\widehat\alpha=\xi^\nu\bar A_\nu^{(M)}+\alpha(t,r)Y_\ell$. 
Canceling the component at the same $\ell$ amounts to a redefinition of the freely specifiable $U(1)$ parameter $\alpha$. 
The remaining magnetic term $-\xi^\nu\bar F^{(M)}_{\nu\mu}$ preserves $\ell$. 
Evaluating the combined transformation on the background~\eqref{fieldback} gives 
\be
\widetilde{\delta A}_0=\delta A_0+\frac{A_0}{f}\dot{\cal T}-hA_0'{\cal R}+\dot\alpha\,,\quad
\widetilde{\delta A}_1=\delta A_1+\frac{A_0}{f}{\cal T}'-\frac{f'A_0}{f^2}{\cal T}+\alpha'\,,\quad
\widetilde{\delta A}_2=\delta A_2+\frac{A_0}{f}{\cal T}-\frac{P}{r^2}\Lambda+\alpha\,,\quad
\widetilde{\delta A}=\delta A+\frac{P}{r^2}\Theta\,.
\label{U1gaugecomponents}
\ee
The terms proportional to $P$ in Eq.~\eqref{U1gaugecomponents} couple the odd-parity parameter $\Lambda$ to the even-parity amplitude $\delta A_2$ and the even-parity parameter $\Theta$ to the odd-parity amplitude $\delta A$ at fixed $\ell$. 

For $\ell\geq2$, we combine a Regge--Wheeler-type coordinate gauge~\cite{Regge:1957td,Thompson:2016fxe,Zhang:2024cbw} with a $U(1)$ gauge condition on $\delta A_2$. 
The resulting conditions are
\be
\widetilde U=\widetilde h_0=\widetilde K=\widetilde G=\widetilde{\delta A}_2=0\,.
\label{RWgauge}
\ee
This gauge is reached by choosing $\Lambda=U/2$, $\Theta=r^2G/2$, $\mathcal{R}=rK/(2h)$, $\mathcal{T}=h_0-\dot\Theta$, and $\alpha=-\delta A_2-(A_0/f)\mathcal{T}+P\Lambda/r^2$.
The dipole and monopole gauge choices are treated in Secs.~\ref{dipole} and \ref{monopole}, respectively. 
We omit tildes after gauge fixing and retain both parity sectors in the derivation of the quadratic action in Sec.~\ref{act2sec}. 

%%%%%%%%%%%%%%
\subsection{Second-order action}
\label{act2sec}
%%%%%%%%%%%%%%

We now substitute the perturbations introduced in Sec.~\ref{pertdecompsec} into the action~\eqref{action} and expand it to second order in the perturbation variables~\cite{Kobayashi:2014wsa,Kase:2021mix,Kase:2023kvq}. 
The terms linear in the perturbations vanish when the background equations are satisfied. 
After integration by parts and angular integration, the second-order action for the $m=0$ representatives can be written as 
\be
S^{(2)}
=
\sum_{\ell}\int \mathrm{d}t\,\mathrm{d}r
\left(
{\cal L}_{\rm odd}
+
{\cal L}_{\rm even}
+
{\cal L}_{\rm mix}
\right)\,,
\label{quadraticaction}
\ee
where $\mathcal{L}_{\rm odd}$ and $\mathcal{L}_{\rm even}$ contain terms constructed solely from odd- and even-parity perturbations, respectively, whereas $\mathcal{L}_{\rm mix}$ represents the mixing of the two parity sectors. 

For notational convenience, we introduce 
\be
L=\ell(\ell+1)\,.
\label{Ldef}
\ee
We normalize $Y_\ell$ by $\int \mathrm{d}\Omega\,Y_\ell^2=1$, where $\mathrm{d}\Omega=\sin\theta\,\mathrm{d}\theta\,\mathrm{d}\varphi$. 
The angular integrals used below are~\cite{Zhang:2023kzs,Zhang:2024cbw,Taniguchi:2025bmc} 
\be
\int_0^{2\pi}\mathrm{d}\varphi\int_0^\pi \mathrm{d}\theta\,
Y_{\ell,\theta}^{\,2}\sin\theta=L\,,
\qquad
\int_0^{2\pi}\mathrm{d}\varphi\int_0^\pi \mathrm{d}\theta\,
\left(
\frac{Y_{\ell,\theta}^{\,2}}{\sin\theta}
+
Y_{\ell,\theta\theta}^{\,2}\sin\theta
\right)
=L^2\,.
\label{angularintegrals}
\ee

In the following expressions, the coefficients are functions of $r$ determined by the background. 
Their explicit expressions are given in Appendix~\ref{coeffsec}. 
The odd-parity part of the second-order Lagrangian is given by
\begin{align}
{\cal L}_{\rm odd}={}&L\Bigg[\alpha_1\left\{\dot W-Q'+\left(\frac{2}{r}+\frac{\tilde\alpha_1}{\alpha_1}\right)Q\right\}^2
+2(\alpha_2\delta A'+\alpha_3\delta A)\left\{\dot W-Q'+\left(\frac{2}{r}+\frac{\tilde\alpha_1}{\alpha_1}\right)Q\right\}
\nonumber\\
&+\alpha_4\dot{\delta A}^{\,2}+\alpha_5\delta A'^{\,2}+(L-2)(\alpha_6W^2+\alpha_7Q^2+\alpha_8Q\delta A)\nonumber\\
&+L\alpha_9\delta A^2+\alpha_{10}W^2+\alpha_{11}Q^2+\alpha_{12}Q\delta A-\frac{\tilde\alpha_1}{\alpha_1}\left\{\tilde\alpha_1Q^2+2(\alpha_2\delta A'+\alpha_3\delta A)Q\right\}\Bigg]\,.
\label{Lodd}
\end{align}
The coefficient $\tilde\alpha_1$ is proportional to $P^2$ and vanishes when the cubic and quartic interactions are switched off, as follows from Appendix~\ref{coeffsec}. 
For $\alpha_1\neq0$, it is convenient to use the shifted combination 
\be
\dot W-Q'+\left(\frac{2}{r}+\frac{\tilde\alpha_1}{\alpha_1}\right)Q\,,
\label{oddshiftedcomb}
\ee
as shown in Eq.~\eqref{Lodd}, in preparation for introducing the auxiliary field $\chi$ in Sec.~\ref{lgeq2}.
The last term in Eq.~\eqref{Lodd} subtracts the extra terms generated by this shift. 
The even-parity part of the second-order Lagrangian is 
\begin{align}
{\cal L}_{\rm even}={}&
H_0\left\{a_1\delta\phi''+a_2\delta\phi'+a_3H_2'+La_4h_1'+(a_5+La_6)\delta\phi+(a_7+La_8)H_2+La_9h_1\right\}
+Lb_1H_1^2\nonumber\\
&+H_1\left(b_2\dot{\delta\phi}'+b_3\dot{\delta\phi}+b_4\dot H_2+Lb_5\dot h_1\right)
+c_1\dot{\delta\phi}\dot H_2
+H_2\left\{c_2\delta\phi'+(c_3+Lc_4)\delta\phi+Lc_5h_1\right\}
+c_6H_2^2\nonumber\\
&+L\left\{d_1\dot h_1^{\,2}+h_1(d_2\delta\phi'+d_3\delta\phi)+d_4h_1^2\right\}
+e_1\dot{\delta\phi}^{\,2}+e_2\delta\phi'^{\,2}+(e_3+Le_4)\delta\phi^2\nonumber\\
&+v_1(\delta A_0'-\dot{\delta A}_1)^2
+(\delta A_0'-\dot{\delta A}_1)\left(v_2H_0+v_3H_2+v_4\delta\phi'+v_5\delta\phi+Lv_6h_1\right)
+\frac{L}{2}v_6h_1\dot{\delta A}_1+v_7H_0^2\nonumber\\
&+Lv_8h_1\delta A_0+Lv_9\delta A_0^2+Lv_{10}\delta A_1^2+Lv_{11}H_1\delta A_1+Lv_{12}H_2\delta A_0+Lv_{13}\delta\phi\,\delta A_0\,.
\label{Leven}
\end{align}
The mixing terms between the odd- and even-parity perturbations are given by 
\begin{align}
{\cal L}_{\rm mix}={}&L\Bigg[
m_1H_0\delta A+m_2H_2\delta A+m_3(f\delta A'+A_0'Q)h_1
+m_4(\delta A_0'-\dot{\delta A}_1)\delta A+(m_5\delta A+m_6Q)\delta A_0
\nonumber\\
&+m_7W\delta A_1+m_8\delta A\,\delta\phi'+(m_9\delta A'+m_{10}\delta A+m_{11}Q)\delta\phi+m_{12}H_0\delta A'+(m_{13}\dot{\delta A}+m_{14}W)H_1\nonumber\\
&+m_{15}QH_2+m_{16}\dot{\delta A}\dot h_1+2(m_{17}h_1+m_{18}\delta A_0+m_{19}\delta\phi)
\left\{\dot W-Q'+\left(\frac{2}{r}+\frac{\tilde\alpha_1}{\alpha_1}\right)Q\right\}
\nonumber\\
&-\frac{2\tilde\alpha_1}{\alpha_1}(m_{17}h_1+m_{18}\delta A_0+m_{19}\delta\phi)Q+m_{20}h_1\dot W+m_{21}Q\delta A_0+m_{22}Qh_1
\Bigg]\,.
\label{Lmix}
\end{align}
The terms proportional to $m_{17}$, $m_{18}$, and $m_{19}$ in Eq.~\eqref{Lmix} use the same shifted combination~\eqref{oddshiftedcomb}. 
The term proportional to $-2\tilde\alpha_1/\alpha_1$ compensates for the shift in these terms. 

We use this gauge-fixed action to extract the propagating degrees of freedom and derive their stability conditions in Sec.~\ref{stabsec}. 

%%%%%%%%%%%%%%%%%%%%%%%%%%%%%%
\section{Dynamical degrees of freedom and stability conditions}
\label{stabsec}
%%%%%%%%%%%%%%%%%%%%%%%%%%%%%%

We extract the propagating degrees of freedom from the second-order action derived in Sec.~\ref{act2sec} and derive the conditions for the absence of ghosts and high-frequency Laplacian instabilities. 
Since the number of propagating modes depends on the multipole number, we treat $\ell\geq2$, $\ell=1$, and $\ell=0$ separately. 

We assume that the quadratic action and the reduction used below are regular in the static exterior region under consideration. 
We require the kinetic matrix of the reduced action to be positive definite. 
We also require strictly positive squared propagation speeds in the high-frequency limits considered below. 

In the perturbation analysis, OpenAI's ChatGPT and Codex assisted with coefficient simplification, kinetic-matrix diagonalization, rechecking the derivation of the angular propagation speeds, and code development for these calculations, as detailed in the AI Use Disclosure.

%%%%%%%%%%%%%%
\subsection{\texorpdfstring{$\ell\geq2$}{ell>=2}}
\label{lgeq2}
%%%%%%%%%%%%%%

On the regular branch considered here, the $\ell\geq2$ sector contains five propagating modes, i.e., one scalar, two vector, and two tensor modes. 
We introduce the auxiliary fields $\chi$ and $V$ to make $Q'$ and $\delta A_0'$ enter the coupled action linearly~\cite{Kase:2023kvq,Zhang:2024cbw,Taniguchi:2025bmc}. 
For $\alpha_1\neq0$ and $v_1\neq0$, we write the equivalent action as
\be
\widetilde S_{\ell\geq2}^{(2)}=\sum_{\ell\geq2}\int \mathrm{d}t\,\mathrm{d}r\left({\cal L}_{\rm odd}^{(\chi)}+{\cal L}_{\rm even}^{(V)}+{\cal L}_{\rm mix}^{\rm rem}\right)\,,
\label{Sauxdecomp}
\ee
where $\mathcal{L}_{\rm odd}^{(\chi)}$ includes the mixing terms proportional to $m_{17}$, $m_{18}$, and $m_{19}$. 
Similarly, $\mathcal{L}_{\rm even}^{(V)}$ includes the mixing term proportional to $m_4$. 
We collect the remaining mixing terms in $\mathcal{L}_{\rm mix}^{\rm rem}$. 

We first consider the $\chi$ sector. 
Equation~\eqref{Lodd} contains the kinetic terms $\dot W^2$ and $\dot{\delta A}{}^2$, suggesting that $W$ and $\delta A$ carry dynamical degrees of freedom. 
By contrast, $Q$ has no time derivative, but its radial derivative appears quadratically through the combination $\dot W-Q'$. 
Therefore, $Q$ cannot be eliminated algebraically from its perturbation equation in the original form of the action. 
To remove the $Q'^2$ term, we introduce the auxiliary field $\chi$~\cite{Heisenberg:2018mgr,Zhang:2024cbw,Kase:2023kvq,DeFelice:2011ka,Kobayashi:2012kh,Kase:2014baa} using the shifted combination~\eqref{oddshiftedcomb} and include the three mixing terms that contain it. 
The resulting contribution to the quadratic Lagrangian is
\begin{align}
{\cal L}_{\rm odd}^{(\chi)}={}&L\Bigg[\alpha_1\Bigg\{2\chi\Bigg(\dot W-Q'+\left(\frac{2}{r}+\frac{\tilde\alpha_1}{\alpha_1}\right)Q+\frac{\alpha_2\delta A'+\alpha_3\delta A+m_{17}h_1+m_{18}\delta A_0+m_{19}\delta\phi}{\alpha_1}\Bigg)-\chi^2\Bigg\}\nonumber\\
&-\frac{(\alpha_2\delta A'+\alpha_3\delta A+m_{17}h_1+m_{18}\delta A_0+m_{19}\delta\phi)^2}{\alpha_1}+\alpha_4\dot{\delta A}^{\,2}+\alpha_5\delta A'^{\,2}+(L-2)(\alpha_6W^2+\alpha_7Q^2+\alpha_8Q\delta A)\nonumber\\
&+L\alpha_9\delta A^2+\alpha_{10}W^2+\alpha_{11}Q^2+\alpha_{12}Q\delta A-\frac{\tilde\alpha_1}{\alpha_1}\Big[\tilde\alpha_1Q^2+2(\alpha_2\delta A'+\alpha_3\delta A+m_{17}h_1+m_{18}\delta A_0+m_{19}\delta\phi)Q\Big]\Bigg]\,.
\label{Loddchi}
\end{align}
Varying Eq.~\eqref{Loddchi} with respect to $\chi$ gives 
\be
\chi=\dot W-Q'+\left(\frac{2}{r}+\frac{\tilde\alpha_1}{\alpha_1}\right)Q+\frac{\alpha_2\delta A'+\alpha_3\delta A+m_{17}h_1+m_{18}\delta A_0+m_{19}\delta\phi}{\alpha_1}\,.
\label{chidef}
\ee
Substituting Eq.~\eqref{chidef} back into Eq.~\eqref{Loddchi} recovers ${\cal L}_{\rm odd}$ and the mixing terms proportional to $m_{17}$, $m_{18}$, and $m_{19}$ in Eq.~\eqref{Lmix}. 
In the full auxiliary-field action, the remaining terms containing $Q'$ or $\dot W$ are linear in those derivatives. 
Consequently, the perturbation equations for $Q$ and $W$ are algebraic in these variables. 

An analogous manipulation is required in the even-parity sector because $\delta A_0'$ appears quadratically through the combination $\delta A_0'-\dot{\delta A}_1$. 
We introduce another auxiliary field $V$~\cite{Zhang:2024cbw,Kase:2023kvq,Gannouji:2021oqz} to rewrite this dependence. 
Including the parity-mixing term proportional to $m_4$, the corresponding part of the Lagrangian is 
\begin{align}
{\cal L}_{\rm even}^{(V)}={}&H_0\Big[a_1\delta\phi''+a_2\delta\phi'+a_3H_2'+La_4h_1'+(a_5+La_6)\delta\phi+(a_7+La_8)H_2+La_9h_1\Big]+Lb_1H_1^2\nonumber\\
&+H_1\Big(b_2\dot{\delta\phi}'+b_3\dot{\delta\phi}+b_4\dot H_2+Lb_5\dot h_1\Big)+c_1\dot{\delta\phi}\dot H_2+H_2\Big[c_2\delta\phi'+(c_3+Lc_4)\delta\phi+Lc_5h_1\Big]+c_6H_2^2\nonumber\\
&+L\Big[d_1\dot h_1^{\,2}+h_1(d_2\delta\phi'+d_3\delta\phi)+d_4h_1^2\Big]+e_1\dot{\delta\phi}^{\,2}+e_2\delta\phi'^{\,2}+(e_3+Le_4)\delta\phi^2\nonumber\\
&+v_1\left\{2V\left[\delta A_0'-\dot{\delta A}_1+\frac{v_2H_0+v_3H_2+v_4\delta\phi'+v_5\delta\phi+Lv_6h_1+Lm_4\delta A}{2v_1}\right]-V^2\right\}\nonumber\\
&-\frac{\left(v_2H_0+v_3H_2+v_4\delta\phi'+v_5\delta\phi+Lv_6h_1+Lm_4\delta A\right)^2}{4v_1}+\frac{L}{2}v_6h_1\dot{\delta A}_1+v_7H_0^2+Lv_8h_1\delta A_0+Lv_9\delta A_0^2\nonumber\\
&+Lv_{10}\delta A_1^2+Lv_{11}H_1\delta A_1+Lv_{12}H_2\delta A_0+Lv_{13}\delta\phi\,\delta A_0\,.
\label{LevenV}
\end{align}
Varying Eq.~\eqref{LevenV} with respect to $V$ gives 
\be
V=\delta A_0'-\dot{\delta A}_1+\frac{v_2H_0+v_3H_2+v_4\delta\phi'+v_5\delta\phi+Lv_6h_1+Lm_4\delta A}{2v_1}\,.
\label{Vdef}
\ee
Substituting Eq.~\eqref{Vdef} back into Eq.~\eqref{LevenV} recovers ${\cal L}_{\rm even}$ and the parity-mixing term proportional to $m_4$ in Eq.~\eqref{Lmix}. 
The remaining terms involving $\delta A_0'$ and $\dot{\delta A}_1$ are linear in these derivatives, so the equations for $\delta A_0$ and $\delta A_1$ are algebraic in those variables. 
The coefficient identities $v_2=v_1A_0'$ and $v_7=v_1A_0'^2/4$ in Appendix~\ref{coeffsec} imply $v_7-v_2^2/(4v_1)=0$. 
Thus $H_0$ enters the auxiliary-field action linearly and acts as a Lagrange multiplier. 

The remaining parity-mixing contribution to the integrand of Eq.~\eqref{Sauxdecomp} is 
\begin{align}
{\cal L}_{\rm mix}^{\rm rem}={}&L\Big[m_1H_0\delta A+m_2H_2\delta A+m_3(f\delta A'+A_0'Q)h_1+(m_5\delta A+m_6Q)\delta A_0+m_7W\delta A_1+m_8\delta A\,\delta\phi'\nonumber\\
&+(m_9\delta A'+m_{10}\delta A+m_{11}Q)\delta\phi+m_{12}H_0\delta A'+(m_{13}\dot{\delta A}+m_{14}W)H_1+m_{15}QH_2+m_{16}\dot{\delta A}\dot h_1\nonumber\\
&+m_{20}h_1\dot W+m_{21}Q\delta A_0+m_{22}Qh_1\Big]\,.
\label{Lmixrem}
\end{align}
Eliminating $\chi$ and $V$ through Eqs.~\eqref{chidef} and \eqref{Vdef} recovers the $\ell\geq2$ part of the second-order action~\eqref{quadraticaction}. 

We now vary the auxiliary-field action~\eqref{Sauxdecomp} with respect to the six nondynamical variables $W$, $Q$, $H_0$, $H_1$, $\delta A_0$, and $\delta A_1$. 
Dividing the equations for $W$ and $Q$ by $L$, we obtain the following constraints 
\begin{align}
0={}&m_{14}H_1+2\big[(L-2)\alpha_6+\alpha_{10}\big]W+m_7\delta A_1-m_{20}\dot h_1-2\alpha_1\dot\chi\,,
\label{eqW}\\
0={}&m_{15}H_2+\frac{2\{\alpha_1[(L-2)\alpha_7+\alpha_{11}]-\tilde\alpha_1^2\}}{\alpha_1}Q
+\frac{\alpha_1[(L-2)\alpha_8+\alpha_{12}]-2\alpha_3\tilde\alpha_1}{\alpha_1}\delta A\nonumber\\
&+\frac{(m_6+m_{21})\alpha_1-2m_{18}\tilde\alpha_1}{\alpha_1}\delta A_0
+\frac{m_{11}\alpha_1-2m_{19}\tilde\alpha_1}{\alpha_1}\delta\phi
+\frac{(m_3A_0'+m_{22})\alpha_1-2m_{17}\tilde\alpha_1}{\alpha_1}h_1
-\frac{2\alpha_2\tilde\alpha_1}{\alpha_1}\delta A'\nonumber\\
&+2\alpha_1\chi'+2\left(\tilde\alpha_1+\alpha_1'+\frac{2\alpha_1}{r}\right)\chi\,,
\label{eqQ}\\
0={}&a_1\delta\phi''+\left(a_2-\frac12A_0'v_4\right)\delta\phi'+a_3H_2'+La_4h_1'
+\left(a_5+La_6-\frac12A_0'v_5\right)\delta\phi
+\left(a_7+La_8-\frac12A_0'v_3\right)H_2\nonumber\\
&+L\left(a_9-\frac12A_0'v_6\right)h_1
+L\left(m_1-\frac12A_0'm_4\right)\delta A+Lm_{12}\delta A'+v_1A_0'V\,,
\label{eqH0}\\
0={}&2Lb_1H_1+Lb_5\dot h_1+Lv_{11}\delta A_1+Lm_{13}\dot{\delta A}+Lm_{14}W+b_2\dot{\delta\phi}'+b_3\dot{\delta\phi}+b_4\dot H_2\,,
\label{eqH1}\\
0={}&Lv_{12}H_2+L\left(m_6+m_{21}-\frac{2m_{18}\tilde\alpha_1}{\alpha_1}\right)Q
+L\left(m_5-\frac{2m_{18}\alpha_3}{\alpha_1}\right)\delta A
+2L\left(v_9-\frac{m_{18}^2}{\alpha_1}\right)\delta A_0\nonumber\\
&+L\left(v_{13}-\frac{2m_{18}m_{19}}{\alpha_1}\right)\delta\phi
+L\left(v_8-\frac{2m_{17}m_{18}}{\alpha_1}\right)h_1
-\frac{2Lm_{18}\alpha_2}{\alpha_1}\delta A'+2Lm_{18}\chi-2(v_1V)'\,,
\label{eqdA0}\\
0={}&2Lv_{10}\delta A_1+Lv_{11}H_1+Lm_7W+2v_1\dot V-\frac{L}{2}v_6\dot h_1\,.
\label{eqdA1}
\end{align}

Following Refs.~\cite{Kobayashi:2014wsa,Kase:2020qvz,Kase:2021mix,Zhang:2024cbw,Taniguchi:2025bmc,Kase:2023kvq}, we combine the radial-derivative terms in Eq.~\eqref{eqH0} by a field redefinition. 
For $a_3\neq0$, we define
\be
\psi=H_2+\frac{La_4}{a_3}h_1+\frac{a_1}{a_3}\delta\phi'\,.
\label{psidef}
\ee
Equivalently, $H_2=\psi-(La_4/a_3)h_1-(a_1/a_3)\delta\phi'$. 
We use this relation to replace $H_2$ and its derivatives in the auxiliary-field action and the constraint equations. 
After this replacement, the terms containing $h_1'$ and $\delta\phi''$ cancel in Eq.~\eqref{eqH0}. 
Since the coefficient of $h_1$ is nonzero, we solve this equation algebraically for $h_1$ in terms of $\psi$, $\delta\phi$, $V$, $\delta A$, and at most first radial derivatives of these variables. 
Since $H_0$ is a Lagrange multiplier, imposing Eq.~\eqref{eqH0} removes the term proportional to $H_0$ from the action~\eqref{Sauxdecomp}. 
We then use the solution for $h_1$ and its derivatives in the action and the remaining constraint equations. 

The five equations~\eqref{eqW}, \eqref{eqQ}, \eqref{eqH1}, \eqref{eqdA0}, and \eqref{eqdA1} are then algebraic in $W$, $Q$, $H_1$, $\delta A_0$, and $\delta A_1$. 
We solve them for these variables where their coefficient matrix is nonsingular. 
Substituting the solutions into the auxiliary-field action~\eqref{Sauxdecomp} and integrating by parts with respect to $t$ and $r$ yields an action for the five dynamical variables 
\be
\vec{\mathcal X}=\left(\psi,\,\delta\phi,\,V,\,\chi,\,\delta A\right)^{\rm T}\,.
\label{dynvariables}
\ee
Up to boundary terms, the reduced action can be written in the matrix form
\be
S_{\ell\geq2}^{(2)}=\sum_{\ell\geq2}\int \mathrm{d}t\,\mathrm{d}r\left[
\dot{\vec{\mathcal X}}^{\,{\rm T}}{\bm K}\dot{\vec{\mathcal X}}
+\vec{\mathcal X}'^{\,{\rm T}}{\bm G}\vec{\mathcal X}'
+\vec{\mathcal X}'^{\,{\rm T}}{\bm S}\vec{\mathcal X}
+\vec{\mathcal X}^{\,{\rm T}}{\bm M}\vec{\mathcal X}
\right]\,.
\label{reducedaction}
\ee
Here the superscript $\mathrm{T}$ denotes transpose. 
The matrices $\bm K$ and $\bm G$ govern the kinetic and radial-gradient terms, respectively. 
The matrix $\bm S$ enters the term with one radial derivative, and $\bm M$ with no $t$ or $r$ derivatives. 
All four matrices are $5\times5$ and depend on $r$ and $\ell$. 
The matrices $\bm K$, $\bm G$, and $\bm M$ are symmetric. 
Integration by parts absorbs the symmetric part of $\bm S$ into $\bm M$, so we choose $\bm S$ to be antisymmetric. 

%%%%%%%%%
\subsubsection{No-ghost conditions}
\label{noghostsec}
%%%%%%%%%

The absence of ghost instabilities requires the kinetic matrix ${\bm K}$ in Eq.~\eqref{reducedaction} to be positive definite. 
In the basis~\eqref{dynvariables}, ${\bm K}$ takes the symmetric form 
\be
{\bm K}=
\begin{pmatrix}
K_{11}&K_{12}&K_{13}&0&K_{15}\\
K_{12}&K_{22}&K_{23}&0&K_{25}\\
K_{13}&K_{23}&K_{33}&K_{34}&K_{35}\\
0&0&K_{34}&K_{44}&0\\
K_{15}&K_{25}&K_{35}&0&K_{55}
\end{pmatrix}\,.
\label{Kmatrix}
\ee
For compactness, we define
\begin{equation}
\Delta_V=v_6^2f-8a_4v_{10}\,,\qquad
\mathcal{K}_1=\frac{4b_4^2v_{10}f}{\Delta_V}\,,\qquad
\mathcal{K}_2=\frac{f^2hb_4^3}{hb_4f(v_6A_0'+2a_4'-2a_9)+2La_4^2}\,,\qquad 
\eta=\frac{b_3}{Lb_4}-\frac{2a_4c_1}{fb_4^2}\,.
\label{basicKdefs}
\end{equation}
In terms of the background coefficients defined in Appendix~\ref{coeffsec}, the nonzero components in Eq.~\eqref{Kmatrix} are
\begin{align}
&K_{11}=\frac{1}{L}\left[\mathcal K_1+\left(\frac{f'}{f}+\frac{b_4'}{b_4}+\frac{La_4}{fhb_4}\right)\mathcal K_2-\frac{\mathcal K_2'}{2}\right]\,,\qquad 
K_{13}=\frac{v_1}{Lb_4}\left(\frac{v_6}{2v_{10}}\mathcal K_1-\frac{A_0'}{f}\mathcal K_2\right)\,,\nonumber\\
&K_{12}=\frac{b_3}{Lb_4}\mathcal K_1+\frac{\mathcal K_2}{2}\left[\eta\left(\frac{f'}{f}+\frac{b_4'}{b_4}+\frac{La_4}{fhb_4}\right)-\frac{2(a_5+La_6)-A_0'v_5}{Lfb_4}\right]+\frac{c_1}{2}-\frac12\left[\mathcal K_2\left\{\frac{b_3}{Lb_4}-\frac{c_1}{rb_4}\left(1+\frac{h\phi'c_1}{b_4}\right)\right\}\right]'\,,\notag\\
&K_{15}=-\frac{m_{16}}{b_4}\left[\mathcal K_1+\left(\frac1r+\frac{3f'}{2f}+\frac{La_4}{fhb_4}\right)\mathcal K_2-b_4^2\left(\frac{\mathcal K_2}{b_4^2}\right)'\right]-\frac{Pv_9}{r^2b_4}\mathcal K_2\,,\nonumber\\
&K_{22}=\frac{b_3^2}{Lb_4^2}\mathcal K_1-\frac{\mathcal K_2}{fb_4}\eta\left[2(a_5+La_6)-A_0'v_5\right]+e_1 -\frac12\left[L\eta^2\mathcal K_2-\frac{2hc_1^2}{b_4}\right]'\,,\quad 
K_{23}=v_1\left[\frac{b_3v_6}{2Lb_4^2v_{10}}\mathcal K_1-\frac{A_0'}{fb_4}\eta\mathcal K_2\right]\,,\nonumber\\
&K_{25}=-\frac{b_3m_{16}}{b_4^2}\mathcal K_1+\left[-\frac{L(2m_1-A_0'm_4)}{2fb_4}\eta+\frac{m_{16}}{fb_4^2}\left\{2(a_5+La_6)-A_0'v_5\right\}\right]\mathcal K_2+\left[\frac{Lm_{16}\mathcal K_2}{b_4}\eta\right]'\,,\nonumber\\
&K_{33}=\frac{v_1^2}{L}\left[\frac{2a_4}{fb_4^2v_{10}}\mathcal K_1-\frac{P^2}{(L-2)\alpha_6r^4}\right]\,,\qquad
K_{34}=-\frac{Pa_4v_1}{2f(L-2)\alpha_6r^2}\,,\qquad 
K_{35}=\frac{v_1m_{16}}{b_4^2}\left(\frac{2A_0'}{f}\mathcal K_2-\frac{v_6}{2v_{10}}\mathcal K_1\right)\,,\nonumber\\
&K_{44}=-\frac{La_4^2}{4f^2(L-2)\alpha_6}\,,\quad K_{55}=L\left[\frac{m_{16}^2}{b_4^2}\mathcal K_1+\frac{2m_{16}(2m_1-A_0'm_4)}{fb_4^2}\mathcal K_2+v_9-2\left(\frac{m_{16}^2}{b_4^2}\mathcal K_2\right)'\right]\,.
\label{eq:Kred_components}
\end{align}
The components $K_{i4}$ and $K_{i5}$ for $i=1,2,3$, which are associated with the mixing of the odd- and even-parity sectors, vanish for $P=0$. 
Hence the kinetic matrix is block diagonal in parity on a purely electric background. 
In the general dyonic theory considered here, these sectors are generally coupled through the kinetic terms. 

By Sylvester's criterion, positive definiteness of ${\bm K}$ is equivalent to requiring all five leading principal minors to be positive. 
Since the corresponding expressions obtained directly from Eq.~\eqref{Kmatrix} are algebraically cumbersome, we instead perform a sequence of nonsingular linear transformations of the dynamical variables. 
At fixed $\ell$, we denote the product of the transformation matrices by $T=T(r)$. 
The kinetic matrix then transforms by congruence as
\be
\vec{\mathcal X}=T\widetilde{\vec{\mathcal X}}\,,\qquad
\widetilde{\bm K}=T^{\rm T}{\bm K}T={\rm diag}(k_1,k_2,k_3,k_4,k_5)\,,
\label{Kcongruence}
\ee
where the explicit transformation matrices are given in Appendix~\ref{app:Ktransformation}. 
Since $T$ is nonsingular, Sylvester's law of inertia guarantees that ${\bm K}$ and $\widetilde{\bm K}$ have the same inertia. 
Thus, on backgrounds for which the transformation is regular, ${\bm K}>0$ is equivalent to $k_i>0$ for all $i=1,\ldots,5$. 

To express the diagonal entries compactly, we introduce the background combinations 
\be
\Xi=m_{16}^2f-2a_4v_9\,,\qquad
\Sigma=ra_4\left[r\left(\frac{f'}{f}+\frac{h'}{h}+\frac{b_4'}{b_4}\right)-2\right]-2r^2a_4'-fPm_{16}-\frac12A_0'r^2v_6
+\frac{f^2hb_4r^2\alpha_7}{a_4}\,.
\label{kineticcombdefs}
\ee
Then, the diagonal entries in Eq.~\eqref{Kcongruence} take the following form after using the background equations 
\be
k_1=-\frac{La_4^2}{4f^2(L-2)\alpha_6}\,,\quad
k_2=-\frac{L\Xi}{2a_4}\,,\quad
k_3=\frac{8a_4v_1^2}{L\Delta_V}\,,\quad
k_4=-\frac{4a_4\Sigma}{f^2b_4h\phi'^2}\,,\quad
k_5=\frac{(L-2)\alpha_7\mathcal K_2^2}{L b_4^2}\,.
\label{kdiag}
\ee
For $\ell\geq2$, we have $L=\ell(\ell+1)>2$. 
We work in the exterior region, where $f>0$ and $h>0$, and assume that the field transformation is regular and that the denominators in the expressions above are nonzero. 
Under the assumptions $a_4\neq0$ and $v_1\neq0$ made in the auxiliary-field construction, the requirements $k_i>0$ are equivalent to the following five no-ghost conditions 
\be
\alpha_6<0\,,\qquad 
a_4\Xi<0\,,\qquad 
a_4\Delta_V>0\,,\qquad 
\frac{a_4}{b_4}\Sigma<0\,,\qquad 
\alpha_7>0\,.
\label{noghostconditions}
\ee
When these inequalities hold, all five propagating modes in the $\ell\geq2$ sector are free of ghost instabilities. 
In the purely electric limit with no parity-violating odd--even mixing, Eq.~\eqref{noghostconditions} recovers the odd-parity no-ghost conditions of Ref.~\cite{Heisenberg:2018mgr} within the common second-order subclass. 
In the same limit, the even-parity conditions agree with those of Ref.~\cite{Zhang:2024cbw}. 
In the lowest-order SVT limit, $f_3=\tilde f_3=f_4=0$, the two conditions involving $\alpha_6$ and $\alpha_7$ are automatically satisfied. 
The remaining three conditions agree with those of the dyonic analysis in Ref.~\cite{Taniguchi:2025bmc}. 

The diagonalization of the kinetic matrix does not necessarily decouple the full perturbation system.
For the radial propagation analysis below, we use the reduced action~\eqref{reducedaction} in the original basis~\eqref{dynvariables}.

%%%%%%%%%
\subsubsection{Radial propagation speeds}
\label{radialstabsec}
%%%%%%%%%

We next consider radial Laplacian stability in the short-wavelength limit at fixed $\ell$. 
We take $\vec{\mathcal X}\simeq\vec{\mathcal X}_0e^{i(\tilde\omega t-\tilde k r)}$, where $\vec{\mathcal X}_0$ is a slowly varying amplitude and $\tilde\omega$ and $\tilde k$ are the coordinate frequency and radial wave number. 
The locally measured frequency and radial wave number are $\omega=\tilde\omega/\sqrt{f}$ and $k=\sqrt{h}\,\tilde k$, so the radial propagation speed in the local orthonormal frame is $c_r=\omega/k=\tilde\omega/(\sqrt{fh}\,\tilde k)$~\cite{Zhang:2024cbw,Taniguchi:2025bmc,Kase:2023kvq}. 
When the radial wavelength is much shorter than the characteristic length scales of the background, the coefficients can be treated as locally constant and the ${\bm S}$ and ${\bm M}$ terms are subleading. 
At leading order in this limit, the perturbation equations reduce to $(\tilde\omega^2{\bm K}+\tilde k^2{\bm G})\vec{\mathcal X}_0=0$. 
Hence, a nontrivial solution requires
\be
\det\!\left(fh\,c_r^2{\bm K}+{\bm G}\right)=0\,.
\label{radialdispersion}
\ee
In the basis~\eqref{dynvariables}, the symmetric radial-gradient matrix has the structure
\be
{\bm G}=\begin{pmatrix}
G_{11}&G_{12}&G_{13}&0&G_{15}\\
G_{12}&G_{22}&G_{23}&0&G_{25}\\
G_{13}&G_{23}&G_{33}&G_{34}&G_{35}\\
0&0&G_{34}&G_{44}&0\\
G_{15}&G_{25}&G_{35}&0&G_{55}
\end{pmatrix}\,.
\label{Gmatrix}
\ee
Using $\Xi$ from Eq.~\eqref{kineticcombdefs} and the combinations $\Delta_V$, $\mathcal K_2$, and $\eta$ from Eq.~\eqref{basicKdefs}, we obtain the following nonzero components of ${\bm G}$ in terms of the background coefficients in Appendix~\ref{coeffsec} 
\begin{align}
G_{11}&=\frac{L\Xi G_{13}^2}{2a_4v_1^2}
+\mathcal K_2^2\left[
-\frac{(2a_4v_3+fb_4v_6)^2}{4v_1b_4^4f^2}
+\frac{2a_4(fb_4c_5+2a_4c_6)}{f^2b_4^4}
-\frac{2\alpha_6}{Lb_4^2}
-\frac{P^2\Delta_V}{8La_4b_4^2r^4}
\right]\,,\nonumber\\
G_{12}&=L\eta G_{11}
+\frac{Lc_1v_6}{2v_1b_4}G_{13}
+\mathcal K_2\left[
\frac{(2a_4v_3+fb_4v_6)(b_4v_4-2hc_1v_3)}
{4v_1fb_4^3}
+\frac{hc_1(fb_4c_5+4a_4c_6)-a_4b_4c_2}
{fb_4^3}
-\frac{d_2}{2b_4}
\right]\,,\nonumber\\
G_{13}&=\frac{v_1\mathcal K_2}{Lhfb_4^2\Xi}\left[a_4(La_4v_6+b_4hfv_8)-\frac{Pm_{16}b_4hf^2v_6}{2r^2}\right]\,,\quad
G_{15}=Lm_{16}\left(-\frac{2G_{11}}{b_4}+\frac{fv_6G_{13}}{4v_1a_4}\right)+\frac{P\mathcal K_2\Delta_V}{8a_4b_4r^2}\,,\nonumber\\
G_{22}&=-L^2\eta^2G_{11}
+2L\eta G_{12}+e_2
+\frac{2hc_1(2hc_1c_6-b_4c_2)}{b_4^2}
+\frac{La_4c_1^2v_6^2}{2b_4^2\Xi}
-\frac{(b_4v_4-2hc_1v_3)^2}{4v_1b_4^2}\,,
\nonumber\\
G_{23}&=L\eta G_{13}+\frac{a_4v_1v_6c_1}{b_4\Xi}\,,\qquad 
G_{25}=\frac{2Lm_{16}}{b_4}(L\eta G_{11}-G_{12})+L\eta G_{15}+\frac{Lm_{16}c_1v_6^2f}{4b_4\Xi}\,,\nonumber\\
G_{33}&=\frac{v_1^2}{L}\left(\frac{2a_4}{\Xi}-\frac{P^2}{(L-2)\alpha_7r^4}\right)\,,\qquad
G_{34}=-\frac{Pa_4v_1}{2r^2(L-2)\alpha_7f}\,,\qquad
G_{35}=-\frac{m_{16}}{b_4}\left(2LG_{13}-\frac{b_4fv_1v_6}{2\Xi}\right)\,,\nonumber\\
G_{44}&=-\frac{La_4^2}{4\alpha_7(L-2)f^2}\,,\qquad 
G_{55}=L\left(v_{10}-\frac{4m_{16}}{b_4}G_{15}-\frac{4Lm_{16}^2}{b_4^2}G_{11}+\frac{fv_6^2v_9}{4\Xi}\right)\,.
\label{eq:Grad_components}
\end{align}

Substituting Eqs.~\eqref{eq:Kred_components} and \eqref{eq:Grad_components} into Eq.~\eqref{radialdispersion} and using the background equations, we obtain two doubly degenerate branches and one isolated branch. 
The first doubly degenerate branch is 
\be
c_{r1}^2=c_{r2}^2=-\frac{\alpha_6}{fh\alpha_7}\,,
\label{cr12}
\ee
and the second is 
\be
c_{r3}^2=c_{r4}^2=-\frac{\Delta_V}{4fh\Xi}=-\frac{v_6^2f-8a_4v_{10}}{4fh(fm_{16}^2-2a_4v_9)}\,.
\label{cr34}
\ee
We refer to Eqs.~\eqref{cr12} and \eqref{cr34} as tensor- and vector-type branches, respectively, because they coincide with the tensor and vector propagation speeds in the purely electric limit with no parity-violating odd--even mixing. 
The remaining scalar-type branch can be written explicitly as 
\be
c_{r5}^{2}=
\frac{(a_4v_4+fhc_1v_6)^2-4v_1\left(a_4^2e_2+a_4fhc_1d_2-f^2h^2c_1^2\alpha_6\right)}
{4v_1fh\left(a_4^2e_1+2a_4hc_1a_6-f^2h^2c_1^2\alpha_7\right)}\,.
\label{crphi}
\ee
For radial Laplacian stability, we require the squared radial propagation speeds to be strictly positive 
\be
-\frac{\alpha_6}{fh\alpha_7}>0\,,\qquad 
-\frac{\Delta_V}{4fh\Xi}>0\,,\qquad 
c_{r5}^2>0\,.
\label{radialconditionsraw}
\ee
The first two inequalities are automatically satisfied once the no-ghost conditions~\eqref{noghostconditions} hold. 
Indeed, $\alpha_6<0$ and $\alpha_7>0$ imply $c_{r1}^2=c_{r2}^2>0$, whereas $a_4\Xi<0$ and $a_4\Delta_V>0$ imply $\Xi\Delta_V<0$ and hence $c_{r3}^2=c_{r4}^2>0$. 

Thus, under the no-ghost conditions, the only additional radial Laplacian stability condition for $\ell\geq2$ is
\be
c_{r5}^2>0\,.
\label{scalarRadialCondition}
\ee
In the same purely electric limit with no parity mixing, the tensor- and vector-type speeds agree with the odd- and even-parity results of Refs.~\cite{Heisenberg:2018mgr,Zhang:2024cbw} in the common theory subclass. 
The scalar-type speed agrees with the result of Ref.~\cite{Zhang:2024cbw} after correcting the coefficient of $rd_2$ in its scalar radial speed\footnote{In Eq.~(4.42) of Ref.~\cite{Zhang:2024cbw}, the combination $c_2+4rd_2$ should read $c_2+rd_2$. 
This correction follows from the expression for $e_2$ in Appendix~A of that reference and is consistent with its monopole action, Eq.~(4.68), which yields $c_r^2=(v_4^2-4v_1e_2)/(4v_1fh e_1)$.}. 
For $f_3=\tilde f_3=f_4=0$, the squared radial propagation speeds reduce to those of the lowest-order dyonic theory in Ref.~\cite{Taniguchi:2025bmc}.

%%%%%%%%%
\subsubsection{Angular propagation speeds}
\label{angularstabsec}
%%%%%%%%%

We next consider the angular propagation speeds in the limit $L=\ell(\ell+1)\gg1$~\cite{Zhang:2024cbw,Taniguchi:2025bmc,Kase:2021mix,Kase:2023kvq}.
Taking the radial component of the local wave vector to vanish and using $k_{\Omega,\rm loc}^2\simeq L/r^2$, we define the squared angular propagation speed as $c_\Omega^2=\omega^2/k_{\Omega,\rm loc}^2\simeq r^2\tilde\omega^2/(fL)$, where $\omega=\tilde\omega/\sqrt f$ is the locally measured frequency. 

In the usual eikonal analysis of purely angular propagation, the radial variation of the perturbation amplitudes is neglected at leading order. 
In the present system, however, the leading-order kinetic terms vanish along the direction in the $(\psi,V)$ subspace identified in Eq.~\eqref{angularleadingkinetic}, which can vary with $r$ in the presence of the $f_3$ or $f_4$ interaction.
Accounting for all five propagating degrees of freedom at leading order in the angular dispersion relation requires retaining the first subleading terms in the original basis, at which order radial derivatives of the original amplitudes can also contribute. 
We therefore apply the radially dependent transformation in Eqs.~\eqref{angularND} and \eqref{angulartransformation} to the reduced action~\eqref{reducedaction}.
As shown in Appendix~\ref{app:angulareikonal}, the radial derivatives of the transformed amplitudes are subleading in the purely angular limit.
The radial derivative of the transformation itself generates contributions from $\bm G$ and $\bm S$ that can survive in the angular dispersion relation.
Using the kinetic and nondifferential matrices $\bm K_\Omega$ and $\bm M_\Omega$ defined in Eq.~\eqref{angulartransformedmatrices}, we obtain the angular dispersion relation at leading order in the large-$L$ expansion as 
\be
\det\left[
\lim_{L\to\infty}\left(
\frac{f}{r^2}c_\Omega^2\bm K_\Omega
+\frac{\bm M_\Omega}{L}
\right)
\right]=0\,.
\label{angulardispersion}
\ee
Here, $\bm M_\Omega$ includes the additional contributions originating from $\bm G$ and $\bm S$ given in Eq.~\eqref{angularmasscorrection}. 
As shown in Eq.~\eqref{angularKlimit}, both $\bm K_\Omega$ and $\bm M_\Omega/L$ become block diagonal in the limit $L\to\infty$, with the corresponding $2\times2$ and $3\times3$ blocks denoted by $\bm K^{(i)}$ and $\bm M^{(i)}$ ($i=2,3$). 
Consequently, the angular dispersion relation~\eqref{angulardispersion} factorizes as 
\be
{\cal P}_2(c_\Omega^2){\cal P}_3(c_\Omega^2)=0\,,
\label{angularfactorization}
\ee
where 
\be
{\cal P}_2(c_\Omega^2)=\det\!\left(fc_\Omega^2{\bm K}^{(2)}+r^2{\bm M}^{(2)}\right)\,,\qquad
{\cal P}_3(c_\Omega^2)=\det\!\left(fc_\Omega^2{\bm K}^{(3)}+r^2{\bm M}^{(3)}\right)\,.
\label{angularpolynomials}
\ee
Under the no-ghost conditions, $\bm K_\Omega$ is positive definite at finite $L$. 
Therefore, the limiting blocks $\bm K^{(2)}$ and $\bm K^{(3)}$ are positive semidefinite. 
As shown in Eq.~\eqref{angularKdetpositive}, the determinants of both blocks are strictly positive on the regular branch considered here, so that $\bm K^{(2)}>0$ and $\bm K^{(3)}>0$. 
To reduce the dispersion relation to an eigenvalue problem for a real symmetric matrix, we define $\bm H^{(i)}=(\bm K^{(i)})^{-1/2}\bm M^{(i)}(\bm K^{(i)})^{-1/2}$ for each block $i=2,3$ using the inverse square root of the positive-definite matrix $\bm K^{(i)}$. 
The characteristic polynomial can then be written as $\mathcal P_i(c_\Omega^2)=\det\!\left(\bm K^{(i)}\right)
\det\!\left(fc_\Omega^2\bm I_i+r^2\bm H^{(i)}\right)$, where $\bm I_i$ is the $i\times i$ identity matrix. 
The matrix $\bm H^{(i)}$ is real symmetric, and each of its eigenvalues $\lambda$ gives a squared angular propagation speed $c_\Omega^2=-r^2\lambda/f$. 
Since $f>0$ in the exterior region, all five squared angular propagation speeds are strictly positive if and only if both $\bm H^{(2)}$ and $\bm H^{(3)}$ are negative definite. 
The matrices $\bm H^{(i)}$ and $\bm M^{(i)}$ are congruent, and congruence preserves negative definiteness. 
Therefore, the necessary and sufficient condition for all five squared angular propagation speeds to be strictly positive is 
\be
{\bm M}^{(2)}<0\,,\qquad 
{\bm M}^{(3)}<0\,.
\label{angularmatrixconditions}
\ee
Reducing these matrix inequalities with the explicit large-$L$ coefficients gives the five angular Laplacian stability conditions 
\be
v_1>0\,,\qquad 
\frac14\alpha_8^2-\alpha_7\alpha_9>0\,,\qquad 
a_4v_9>0\,,\qquad 
\widehat{M}_{22}<0\,,\qquad 
\overline{M}_{33}<0\,,
\label{angularconditions}
\ee
where $\widehat{M}_{22}$ and $\overline{M}_{33}$ are defined in Eqs.~\eqref{angularauxdefs} and \eqref{angularSchurdefs}, respectively. 

In the absence of both magnetic charge and odd--even parity mixing, the odd-parity angular speeds agree with those of Ref.~\cite{Heisenberg:2018mgr}, and the even-parity vector speed agrees with that of Ref.~\cite{Zhang:2024cbw}.
Upon setting the additional contribution $\Delta\bm M^{(3)}=0$ in Eq.~\eqref{angularmasscorrectionlimit}, the even-parity tensor--scalar factor agrees with the quadratic factor in Eq.~(4.50) of Ref.~\cite{Zhang:2024cbw} after the algebraic corrections given below\footnote{
In the second relation in Eq.~(4.47) of Ref.~\cite{Zhang:2024cbw}, the factor $\tilde K_{33}^{(0)}$ on the right-hand side should be $\tilde M_{33}^{(0)}$. 
In Eq.~(4.49), the factor $v_1$ in the denominator of $M_2$ should be removed. 
In Eqs.~(4.50) and (4.56), the numerical factor in the denominator of the squared term should be $16$ in place of $4$.}. 
Under the same regularity and no-ghost assumptions, the last two inequalities in Eq.~\eqref{angularconditions}, evaluated with $\Delta\bm M^{(3)}=0$, are jointly equivalent to the strict forms of Eqs.~(4.55) and (4.56) of that reference, respectively taken as conditions on the sum and product of the two roots. 
In the lowest-order SVT limit, $f_3=\tilde f_3=f_4=0$, we have $v_6=0$ and hence $u=0$ from Eq.~\eqref{uwdef}, so that $\Delta\bm M^{(3)}$ vanishes according to Eq.~\eqref{angularDeltaM}. 
In this limit, Eq.~\eqref{angularconditions} recovers the angular Laplacian stability conditions derived in Ref.~\cite{Taniguchi:2025bmc} in the domain where all squared angular propagation speeds are strictly positive. 

Thus, on the regular nondegenerate branch for $\ell\geq2$, the complete set of local no-ghost conditions and high-frequency Laplacian stability conditions along the radial and angular directions consists of the five no-ghost conditions~\eqref{noghostconditions}, the scalar radial condition~\eqref{scalarRadialCondition}, and the five angular conditions~\eqref{angularconditions}, namely 
\begin{align}
&\alpha_6<0\,,\qquad a_4\Xi<0\,,\qquad a_4\Delta_V>0\,,\qquad \frac{a_4}{b_4}\Sigma<0\,,\qquad \alpha_7>0\,,\qquad c_{r5}^2>0\,,\nonumber\\
&v_1>0\,,\qquad \frac14\alpha_8^2-\alpha_7\alpha_9>0\,,\qquad a_4v_9>0\,,\qquad \widehat{M}_{22}<0\,,\qquad \overline{M}_{33}<0\,.
\label{allstabilityconditions}
\end{align}
For a given background solution, these inequalities are required to hold throughout the static exterior region $r>r_h$, wherever the above reduction remains regular. 

%%%%%%%%%%%%%%
\subsection{\texorpdfstring{$\ell=1$}{ell=1}}
\label{dipole}
%%%%%%%%%%%%%%

We next consider the dipole sector, $\ell=1$ ($L=2$). 
At this multipole, the tensor-type propagating degrees of freedom are absent. 
Among the metric perturbations given in Eq.~\eqref{metricpert}, $U$ drops out of the second-order action, and $K$ and $G$ appear only through $K-G$~\cite{Kase:2023kvq,Zhang:2024cbw,Taniguchi:2025bmc,Kobayashi:2014wsa,Kase:2021mix}. 
For $\phi'\neq0$, Eq.~\eqref{evengaugetrans} gives $\widetilde{\delta\phi}=0$ and $\widetilde K-\widetilde G=0$ upon choosing $\mathcal R=\delta\phi/(h\phi')$ and $\Theta=rh\mathcal R-r^2(K-G)/2$. 
We use $\Lambda$ to impose $W=0$, which replaces the condition $U=0$ used for $\ell\geq2$. 
The temporal coordinate parameter $\mathcal T$ and the $U(1)$ parameter $\alpha$ set $h_0$ and $\delta A_2$ to zero, respectively. 
The resulting gauge conditions are 
\be
W=0\,,\qquad 
K-G=0\,,\qquad 
\delta\phi=0\,,\qquad 
h_0=0\,,\qquad 
\delta A_2=0\,.
\label{dipolegauge}
\ee
As is characteristic of low multipoles, the gauge condition $W=0$ allows a residual coordinate transformation with $\Lambda=C(t)r^2$, where $C(t)$ is arbitrary. 
At $\ell=1$, the harmonic associated with $U$ vanishes, so the residual coordinate transformation generated by $\Lambda$ affects only the dipole amplitudes $Q$ and $\delta A_2$. 
To preserve $\delta A_2=0$, we choose $\alpha=PC(t)$ to cancel the shift $-PC(t)$ induced by $\Lambda$ in Eq.~\eqref{U1gaugecomponents}. 
Under this combined transformation, $Q\to Q-r^2\dot C$ and $\delta A_0\to\delta A_0+P\dot C$. 
The variables $\psi$ in Eq.~\eqref{psidef} and $\delta A$ are invariant under this transformation. 
The shift in $\delta A_0$ is independent of $r$ and $\delta A_1$ is unchanged, so $\delta A_0'-\dot{\delta A}_1$ and hence $V$ in Eq.~\eqref{Vdef} are invariant. 
In Eq.~\eqref{chidef}, the shifts in $Q$ and $\delta A_0$ cancel by $\tilde\alpha_1=Pm_{18}/r^2$, so $\chi$ is also invariant. 

Thus, we introduce the auxiliary fields $\chi$ and $V$ in the same way as in the $\ell\geq2$ sector. 
We obtain the dipole auxiliary action from the integrand of Eq.~\eqref{Sauxdecomp} with $L=2$ after imposing $K-G=h_0=\delta A_2=\delta\phi=0$. 
We vary with respect to $W$ before imposing $W=0$ to retain its constraint equation~\cite{Kase:2020qvz,Kase:2023kvq,Taniguchi:2025bmc}. 
As in the $\ell\geq2$ sector, we use Eq.~\eqref{psidef} at $L=2$ and $\delta\phi=0$ to define $\psi=H_2+({2a_4}/{a_3})h_1$ and use this relation to replace $H_2$ and its derivatives by $\psi$, $h_1$, and their derivatives. 
After imposing $W=0$, the six constraint equations are
\begin{align}
0={}&m_{14}H_1+m_7\delta A_1-m_{20}\dot h_1-2\alpha_1\dot\chi\,,
\label{eqWdip}\\
0={}&m_{15}\psi+2\left(\alpha_{11}-\frac{\tilde\alpha_1^2}{\alpha_1}\right)Q
+\left(\alpha_{12}-\frac{2\tilde\alpha_1\alpha_3}{\alpha_1}\right)\delta A
+\left(m_6+m_{21}-\frac{2\tilde\alpha_1m_{18}}{\alpha_1}\right)\delta A_0\nonumber\\
&+\left(m_3A_0'+m_{22}-\frac{2\tilde\alpha_1m_{17}}{\alpha_1}-\frac{2a_4m_{15}}{a_3}\right)h_1
-\frac{2\tilde\alpha_1\alpha_2}{\alpha_1}\delta A'
+2\alpha_1\chi'+2\left(\tilde\alpha_1+\alpha_1'+\frac{2\alpha_1}{r}\right)\chi\,,
\label{eqQdip}\\
0={}&a_3\psi'+\left(a_7+2a_8-\frac12A_0'v_3\right)\psi+v_1A_0'V+2m_{12}\delta A'+(2m_1-A_0'm_4)\delta A\nonumber\\
&+\left[2a_9-A_0'v_6-2a_4'+\frac{2a_4a_3'}{a_3}-\frac{2a_4}{a_3}\left(a_7+2a_8-\frac12A_0'v_3\right)\right]h_1\,,
\label{eqH0dip}\\
0={}&4b_1H_1+2v_{11}\delta A_1+2m_{13}\dot{\delta A}+b_4\dot\psi+2\left(b_5-\frac{b_4a_4}{a_3}\right)\dot h_1\,,
\label{eqH1dip}\\
0={}&\left(m_6+m_{21}-\frac{2\tilde\alpha_1m_{18}}{\alpha_1}\right)Q
+\left(m_5-\frac{2\alpha_3m_{18}}{\alpha_1}\right)\delta A
+2\left(v_9-\frac{m_{18}^2}{\alpha_1}\right)\delta A_0\nonumber\\
&+\left(v_8-\frac{2m_{17}m_{18}}{\alpha_1}-\frac{2a_4v_{12}}{a_3}\right)h_1+v_{12}\psi
-\frac{2\alpha_2m_{18}}{\alpha_1}\delta A'+2m_{18}\chi-(v_1V)'\,,
\label{eqdA0dip}\\
0={}&2v_{10}\delta A_1+v_{11}H_1+v_1\dot V-\frac12v_6\dot h_1\,.
\label{eqdA1dip}
\end{align}
Equation~\eqref{eqH0dip} is algebraic in $h_1$, with coefficient $-fb_4^2/\mathcal K_2$ at $L=2$. 
We solve this equation for $h_1$ in terms of $\psi$, $V$, $\delta A$, and their derivatives on the regular branch. 
Imposing Eq.~\eqref{eqH0dip} removes the term linear in $H_0$ from the action. 
We then use the solution for $h_1$ and its derivatives in the action and the remaining constraints. 
Subtracting $(P/r^2)$ times Eq.~\eqref{eqdA1dip} from Eq.~\eqref{eqWdip} and $(P/r^2)$ times Eq.~\eqref{eqdA0dip} from Eq.~\eqref{eqQdip} yields 
\be
\partial_t\left(\frac{r^2a_4}{f}\chi+Pv_1V\right)=0\,,\qquad
\partial_r\left(\frac{r^2a_4}{f}\chi+Pv_1V\right)=0\,.
\label{chiconstraintdip}
\ee
Writing the constant value of $r^2a_4\chi/f+Pv_1V$ as $-C_{\rm dip}$, we obtain
\be
\chi=-\frac{f}{r^2a_4}\left(Pv_1V+C_{\rm dip}\right)\,.
\label{chisol_dip}
\ee
Equation~\eqref{chisol_dip} therefore fixes $\chi$ in terms of $V$ and the integration constant $C_{\rm dip}$. 
Since $C_{\rm dip}$ does not contribute to the principal kinetic or radial-gradient terms, we set $C_{\rm dip}=0$ for the local stability analysis. 
The coefficient matrix of $H_1$ and $\delta A_1$ in Eqs.~\eqref{eqH1dip} and \eqref{eqdA1dip} has determinant $-\Delta_V/(2f)$, so these variables can be determined for $\Delta_V\neq0$. 
Using the coefficient relations in Appendix~\ref{coeffsec}, Eq.~\eqref{eqdA0dip} contains $Q$ and $\delta A_0$ only through the residual-gauge-invariant combination $\delta A_0+(P/r^2)Q$, with coefficient $-\Xi/a_4$. 
This combination can therefore be determined for $\Xi\neq0$. 
After imposing Eq.~\eqref{chiconstraintdip}, the action depends on $Q$ and $\delta A_0$ only through this combination. 

After substituting all constraint solutions into the action and performing integrations by parts, the reduced dipole action can be written as
\be
S_{\ell=1}^{(2)}=\int \mathrm{d}t\,\mathrm{d}r\left[
\dot{\vec{\mathcal X}}_{\rm dip}^{\,\rm T}{\bm K}_{\rm dip}\dot{\vec{\mathcal X}}_{\rm dip}
+\vec{\mathcal X}_{\rm dip}'^{\,\rm T}{\bm G}_{\rm dip}\vec{\mathcal X}_{\rm dip}'
+\vec{\mathcal X}_{\rm dip}'^{\,\rm T}{\bm S}_{\rm dip}\vec{\mathcal X}_{\rm dip}
+\vec{\mathcal X}_{\rm dip}^{\,\rm T}{\bm M}_{\rm dip}\vec{\mathcal X}_{\rm dip}\right]\,,
\label{dipoleaction}
\ee
with
\be
\vec{\mathcal X}_{\rm dip}=(\psi,V,\delta A)^{\rm T}\,.
\label{dipvariables}
\ee
In the gauge $\delta\phi=0$, the scalar degree of freedom is encoded in the metric combination $\psi$. 
The dipole sector therefore contains one scalar and two vector propagating degrees of freedom. 

The no-ghost conditions follow by diagonalizing $\bm K_{\rm dip}$ using the transformation $T_{\rm dip}$ given in Eq.~\eqref{eq:Tdip}. 
The resulting three independent conditions coincide with those for the scalar and vector sectors at $\ell\geq2$, 
\be
\frac{a_4}{b_4}\Sigma<0\,,\qquad 
a_4\Delta_V>0\,,\qquad 
a_4\Xi<0\,.
\label{dipolenoghost}
\ee
The squared radial propagation speeds of the two vector-type modes are both $-\Delta_V/(4fh\Xi)$, coinciding with $c_{r3}^2$ and $c_{r4}^2$ for $\ell\geq2$ in Eq.~\eqref{cr34}, while that of the remaining scalar-type mode coincides with $c_{r5}^2$ in Eq.~\eqref{crphi}.
Consequently, once the no-ghost conditions~\eqref{noghostconditions} and the scalar radial condition~\eqref{scalarRadialCondition} are imposed, the dipole sector introduces no additional no-ghost or short-wavelength radial stability conditions. 
Since $\ell=1$ is fixed, there is no separate large-$L$ angular eikonal limit in the dipole sector.

%%%%%%%%%%%%%%
\subsection{\texorpdfstring{$\ell=0$}{ell=0}}
\label{monopole}
%%%%%%%%%%%%%%

We finally consider the monopole sector, $\ell=0$ ($L=0$). 
Since $Y_{0,\theta}=Y_{0,\theta\theta}=0$, the harmonics multiplying $h_0$, $h_1$, $G$, $Q$, $W$, $U$, $\delta A_2$, and $\delta A$ vanish identically. 
Only $K=0$ among the conditions in Eq.~\eqref{RWgauge} applies to the monopole sector~\cite{Kase:2023kvq,Zhang:2024cbw,Taniguchi:2025bmc}. 
From Eq.~\eqref{evengaugetrans}, this condition fixes $\mathcal R$, whereas $\mathcal T$ remains unfixed because $h_0$ is absent. 
Likewise, $\alpha$ remains unfixed because $\delta A_2$ is absent. 
After imposing $K=0$, the scalar perturbation $\delta\phi$ is invariant under the residual $\mathcal T$ and $\alpha$ transformations. 

We obtain the monopole auxiliary-field action by setting $L=0$ in Eq.~\eqref{LevenV}. 
Varying with respect to $H_0$, $H_1$, $\delta A_0$, and $\delta A_1$ gives
\begin{align}
0={}&a_3H_2'+\left(a_7-\frac12 v_3A_0'\right)H_2+a_1\delta\phi''+\left(a_2-\frac12 v_4A_0'\right)\delta\phi'
+\left(a_5-\frac12 v_5A_0'\right)\delta\phi+v_1A_0'V\,,
\label{eqH0mono}\\
0={}&b_2\dot{\delta\phi}'+b_3\dot{\delta\phi}+b_4\dot H_2\,,
\label{eqH1mono}\\
0={}&-2(v_1V)'\,,
\label{eqA0mono}\\
0={}&2v_1\dot V\,.
\label{eqA1mono}
\end{align}
On the regular branch with $v_1\neq0$, Eqs.~\eqref{eqA0mono} and \eqref{eqA1mono} imply
\be
V(t,r)=\frac{C_{{\rm mp},1}}{v_1(r)}\,,
\label{Vmono}
\ee
where $C_{{\rm mp},1}$ is independent of both $t$ and $r$. 
To eliminate $H_2$, we introduce
\be
\Phi\equiv2hc_1\delta\phi'+b_3\delta\phi+b_4H_2\,.
\label{Phimono}
\ee
Using $b_2=2hc_1$ and the coefficient relations collected in Appendix~\ref{coeffsec}, Eqs.~\eqref{eqH0mono} and \eqref{eqH1mono} reduce to
\be
\left(-\frac{f}{2}\Phi+C_{{\rm mp},1}A_0\right)'=0\,,
\qquad
\dot\Phi=0\,.
\label{Phieqsmono}
\ee
Integrating these equations gives 
\be
\Phi(t,r)=\frac{2\left[C_{{\rm mp},1}A_0(r)+C_{{\rm mp},2}\right]}{f(r)}\,,
\label{Phisolmono}
\ee
where $C_{{\rm mp},2}$ is another spacetime-independent integration constant. 
Equations~\eqref{Vmono} and \eqref{Phisolmono} thus fix $V$ and $\Phi$ in terms of the two constants. 
The kinetic and radial-gradient coefficients of the scalar perturbation are independent of these constants, so we set $C_{{\rm mp},1}=C_{{\rm mp},2}=0$ for the local stability analysis. 

With this choice, $V=0$ and $\Phi=0$, and for $b_4\neq0$ Eq.~\eqref{Phimono} gives
\be
H_2=-\frac{2hc_1\delta\phi'+b_3\delta\phi}{b_4}\,.
\label{H2mono}
\ee
The terms containing the Lagrange multipliers vanish once their constraints are imposed. 
Substituting $V=0$ and Eq.~\eqref{H2mono} into the remaining terms of the auxiliary-field action at $L=0$ and integrating by parts yields
\be
S_{\ell=0}^{(2)}=\int \mathrm{d}t\,\mathrm{d}r\left[{\cal K}_{\rm mon}\dot{\delta\phi}^{\,2}+{\cal G}_{\rm mon}\delta\phi'^{\,2}+{\cal M}_{\rm mon}\delta\phi^2\right]\,.
\label{monopoleaction}
\ee
Thus, the monopole sector contains one propagating scalar degree of freedom. 
The kinetic and radial-gradient coefficients are
\be
\mathcal K_{\rm mon}
=e_1-\frac{c_1b_3}{b_4}+\left(\frac{hc_1^2}{b_4}\right)'\,,\qquad
\mathcal G_{\rm mon}
=e_2-\frac{2hc_1c_2}{b_4}+\frac{4h^2c_1^2c_6}{b_4^2}
-\frac{1}{4v_1}\left(v_4-\frac{2hc_1v_3}{b_4}\right)^2\,.
\ee
Using the coefficient relations in Appendix~\ref{coeffsec}, we find $\mathcal K_{\rm mon}=k_4$ with $k_4$ given in Eq.~\eqref{kdiag}. 
The positivity of $\mathcal K_{\rm mon}$ is therefore equivalent to the scalar no-ghost condition in Eq.~\eqref{noghostconditions},
\be
\frac{a_4}{b_4}\Sigma<0\,.
\label{monopolenoghost}
\ee
The squared radial propagation speed in the high-frequency limit of Eq.~\eqref{monopoleaction} is
\be
c_{r,{\rm mon}}^2=-\frac{\mathcal G_{\rm mon}}{fh\,\mathcal K_{\rm mon}}\,.
\label{monopolespeed}
\ee
Substituting the coefficients above and using the relations in Appendix~\ref{coeffsec} gives $c_{r,{\rm mon}}^2=c_{r5}^2$ in Eq.~\eqref{crphi}. 
Hence, the monopole sector introduces no additional no-ghost or short-wavelength radial stability conditions. 
Since $L=0$ is fixed, there is no separate large-$L$ angular limit in this sector. 

%%%%%%%%%%%%%%%%%%%%%%%%%%%%%%
\section{Application to concrete models}
\label{appsec}
%%%%%%%%%%%%%%%%%%%%%%%%%%%%%%

In this section, we apply the local no-ghost and high-frequency Laplacian stability conditions~\eqref{allstabilityconditions} to the asymptotically flat solutions constructed in Ref.~\cite{Kitagawa:2026tcl}. 
We separately consider the $f_3$-Ia and $g_3$-Ia solutions, both arising from shift-symmetric cubic SVT interactions. 
Both solutions admit a continuous Reissner--Nordstr\"om limit as their respective cubic couplings vanish. 
The $f_3$-Ia solution extends the purely electric hairy solution found in Ref.~\cite{Heisenberg:2018vti}.
The scalar hair of the $g_3$-Ia solution is supported by the magnetic charge and vanishes in the purely electric limit. 

%%%%%%%%%%%%%%
\subsection{\texorpdfstring{$f_3$}{f3}-Ia solution}
\label{f3Iasec}
%%%%%%%%%%%%%%

We consider the $f_3$-Ia solution with $f_2=X+F$, $f_3=\beta_3$, and $\tilde f_3=f_4=\tilde f_4=0$, where $\beta_3$ is a constant coupling parameter.
As shown in Ref.~\cite{Kitagawa:2026tcl}, horizon regularity and shift-current conservation give $J_\phi=0$. 
Equations~\eqref{JA} and \eqref{Jphi} then yield 
\be
J_\phi =\sqrt{fh}\left[-r^2\phi'+2\beta_3 r\left(\frac{hA_0'^2}{f}-\frac{P^2}{r^4}\right)\right]=0\,,\qquad 
J_A = r^2\sqrt{\frac{h}{f}}A_0'Z=-Q_e\,,\qquad
Z\equiv1+\frac{4\beta_3h\phi'}{r}\,,
\label{Current_phi_f31a}
\ee
where $Q_e$ is the conserved electric charge. 

We consider exterior solutions with $\beta_3Q_e\neq0$. 
Since $\phi'$ is finite at the horizon, $Z\to1$ as $r\to r_h$. 
Moreover, $J_A=-Q_e\neq0$ and regularity of the electric field exclude $Z=0$ at any finite exterior radius. 
Continuity therefore implies $Z>0$ throughout the exterior. 

Eliminating $A_0'$ from the two currents gives $\phi'=2\beta_3(Q_e^2/Z^2-P^2)/r^5$. 
For $P^2=Q_e^2$, this equation implies $\phi'[1+8\beta_3^2Q_e^2h(Z+1)/(r^6Z^2)]=0$. 
Since $h>0$ and $Z>0$, the second factor is strictly positive, and hence $\phi'=0$. 
The background then reduces to the dyonic Reissner--Nordstr\"om solution with a constant scalar field. 
On the other hand, for $P^2\neq Q_e^2$, a zero of $\phi'$ would imply $Z=1$ and consequently $P^2=Q_e^2$. 
Thus $\phi'$ never vanishes in the regular exterior of the $P^2\neq Q_e^2$ branch, which we consider below. 

%%%%%%%%%%%%%%
\subsubsection{No-ghost conditions}
%%%%%%%%%%%%%%

We first examine the general no-ghost conditions in Eq.~\eqref{noghostconditions}. 
For the $f_3$-Ia solution, the background coefficients are $a_4=\Mpl^2\sqrt{fh}/2$, $b_4=\Mpl^2r\sqrt{h/f}$, $\alpha_7=\Mpl^2/(4r^2\sqrt{fh})$, and $\alpha_6=-fh\alpha_7$. 
Since $f,h>0$ in the exterior, we have $a_4>0$, $b_4>0$, $\alpha_7>0$, and $\alpha_6<0$. 
Thus, the two tensor no-ghost conditions in Eq.~\eqref{noghostconditions} are automatically satisfied. 

Next, using Eq.~\eqref{Current_phi_f31a} and the background metric equations~\eqref{E00back} and \eqref{E11back}, we obtain 
\begin{equation}
\frac{a_4}{b_4}\Sigma
=-\frac{r^2f^{3/2}\sqrt h}{8}\phi'^2<0\,,
\label{f3Ia_Sigma_onshell}
\end{equation}
where the strict inequality follows from $\phi'\neq0$ for $P^2\neq Q_e^2$. 
Therefore, the scalar no-ghost condition is also satisfied. 

The remaining two no-ghost conditions in Eq.~\eqref{noghostconditions} are $a_4\Xi<0$ and $a_4\Delta_V>0$. 
Evaluating $\Xi$ and $\Delta_V$ for this model using the background coefficients given in Appendix~\ref{coeffsec}, we find that these conditions are equivalent to $\mathcal N_1>0$ and $\mathcal N_2>0$, respectively, where
\begin{align}
\mathcal N_1
&\equiv 1+\beta_3\left(2h\phi''+h'\phi'+\frac{2h\phi'}{r}\right)
-\frac{2\beta_3^2hP^2\phi'^2}{\Mpl^2r^4}\,,
\label{f3Ia_ng1}\\
\mathcal N_2
&\equiv 1+\beta_3h\phi'\left(\frac{f'}{f}+\frac{2}{r}\right)
+\frac{2\beta_3^2h^2A_0'^2\phi'^2}{\Mpl^2f}\,.
\label{f3Ia_ng2}
\end{align}
%

%%%%%%%%%%%%%%
\subsubsection{Radial Laplacian stability}
%%%%%%%%%%%%%%
%
For the $f_3$-Ia solution considered here, the tensor-type modes propagate at the speed of light, $c_{r1}^2=c_{r2}^2=1$.
The two vector-type modes have identical squared radial propagation speeds, $c_{r3}^2=c_{r4}^2=-\Delta_V/(4fh\Xi)>0$, which are positive under the no-ghost conditions $\mathcal N_1>0$ and $\mathcal N_2>0$. 
The cubic scalar-vector interaction also modifies the squared radial propagation speed of the scalar-type mode as 
\begin{equation}
c_{r5}^2=1+\frac{16\beta_3^2h^2A_0'^2}{r^2fZ}>0\,.
\label{f3Ia_cr5}
\end{equation}
Since $f,h,Z>0$ throughout the exterior region, the correction term is nonnegative. 
Consequently, the no-ghost conditions also ensure radial Laplacian stability for all five modes on this background. 

%%%%%%%%%%%%%%
\subsubsection{Angular Laplacian stability}
%%%%%%%%%%%%%%

We now examine the five angular Laplacian stability conditions in Eq.~\eqref{angularconditions}. 
For the $f_3$-Ia solution considered here, three of these conditions are automatically satisfied by the properties of the background solution and the no-ghost conditions. 
First, using $f,h,Z>0$ throughout the exterior, we obtain $v_1=({r^2}/{2})\sqrt{{h}/{f}}\,Z>0$. 
Second, since $a_4>0$, the no-ghost condition $a_4\Xi<0$ implies $\Xi<0$. 
Hence, $a_4v_9=-\Xi/{2}+(\beta_3^2hP^2\phi'^2)/(2r^4)>0$, which in turn implies $v_9>0$. 
Finally, using the background equations, we find that $\widehat M_{22}$ in Eq.~\eqref{angularauxdefs} reduces to
\begin{equation}
\widehat M_{22}
=-\frac12\sqrt{\frac{f}{h}}\left(1+\frac{r^2\phi'^2}{2\Mpl^2}\right)-\frac{\mathfrak m_5^2}{4a_4^2v_9}<0\,,
\label{f3Ia_Mhat22_auto}
\end{equation}
where $\mathfrak m_5$ is also defined in Eq.~\eqref{angularauxdefs}. 
As shown above, the no-ghost condition $a_4\Xi<0$ implies $v_9>0$, and hence $\widehat M_{22}<0$ is automatically satisfied.

The remaining two conditions must be examined separately. 
Since $\alpha_8=0$ and $\alpha_7>0$ in this model, the condition $\alpha_8^2/4-\alpha_7\alpha_9>0$ reduces to $\alpha_9<0$. 
Substituting the expression for $\alpha_9$ and using $f,h>0$ in the exterior, we find that this condition is equivalent to $\mathcal A_1>0$, where 
\begin{equation}
\mathcal A_1\equiv
1+\beta_3\left(2h\phi''+h'\phi'+h\phi'\frac{f'}{f}\right)\,.
\label{f3Ia_ang2}
\end{equation}
The other remaining angular Laplacian stability condition is $\mathcal A_2>0$, where
\begin{equation}
\mathcal A_2\equiv-\overline M_{33}\,,
\label{f3Ia_ang_schur}
\end{equation}
and $\overline M_{33}$ is the Schur complement in Eq.~\eqref{angularSchurdefs}, evaluated with the correction $\Delta\bm M^{(3)}$ in Eq.~\eqref{angularmasscorrectionlimit}. 

Combining the above results, we find that, under the regularity assumptions of Sec.~\ref{lgeq2}, the no-ghost and high-frequency Laplacian stability conditions for the $f_3$-Ia solution reduce to four inequalities. 
These consist of two no-ghost conditions and two angular Laplacian stability conditions, as summarized in Table~\ref{tab:f3Ia_reduction}. 
\begin{table*}[h]
\centering
\footnotesize
\renewcommand{\arraystretch}{1.4}
\setlength{\tabcolsep}{4pt}
\begin{tabular*}{\textwidth}
{@{\extracolsep{\fill}}llll@{}}
\hline\hline

Mode or block
& General condition
& Basis for reduction
& Status\\

\hline
\multicolumn{4}{@{}l}{
\textbf{No-ghost conditions}
[Eq.~\eqref{noghostconditions}]
}\\

Tensor
& $\alpha_6<0,\ \alpha_7>0$
& $\alpha_7=M_{\rm pl}^2/(4r^2\sqrt{fh})$,
  $\alpha_6=-fh\alpha_7$
& Automatic\\

Vector
& $a_4\Xi<0$
& Substitution of the model coefficients
& $\mathcal N_1>0$ [Eq.~\eqref{f3Ia_ng1}]\\

Vector
& $a_4\Delta_V>0$
& Substitution of the model coefficients
& $\mathcal N_2>0$ [Eq.~\eqref{f3Ia_ng2}]\\

Scalar
& $(a_4/b_4)\Sigma<0$
& $(a_4/b_4)\Sigma=-r^2f^{3/2}\sqrt{h}\phi'^2/8$
& Automatic\\

\hline
\multicolumn{4}{@{}l}{
\textbf{Radial Laplacian stability}
[Eqs.~\eqref{cr12}--\eqref{crphi}]
}\\

Tensor
& $c_{r1}^2=c_{r2}^2>0$
& $c_{r1}^2=c_{r2}^2=1$
& Automatic\\

Vector
& $c_{r3}^2=c_{r4}^2>0$
& $c_{r3}^2=c_{r4}^2=-\Delta_V/(4fh\Xi)$
& Follows from $\mathcal N_1>0$ and $\mathcal N_2>0$\\

Scalar
& $c_{r5}^2>0$
& $c_{r5}^2=1+16\beta_3^2h^2A_0'^2/(r^2fZ)$
& Automatic\\

\hline
\multicolumn{4}{@{}l}{
\textbf{Angular Laplacian stability}
[Eq.~\eqref{angularconditions}]
}\\

$2\times2$ block
& $v_1>0$
& $v_1=(r^2/2)\sqrt{h/f}\,Z$
& Automatic\\

$2\times2$ block
& $\alpha_8^2/4-\alpha_7\alpha_9>0$
& Substitution of the model coefficients
& $\mathcal A_1>0$ [Eq.~\eqref{f3Ia_ang2}]\\

$3\times3$ block
& $a_4v_9>0$
& $a_4v_9=-\Xi/2+\beta_3^2hP^2\phi'^2/(2r^4)$
& Follows from $\mathcal N_1>0$\\

$3\times3$ block
& $\widehat M_{22}<0$
& Eq.~\eqref{f3Ia_Mhat22_auto} with $v_9>0$
& Follows from $\mathcal N_1>0$\\

$3\times3$ block
& $\overline M_{33}<0$
& Retained in its general form
& $\mathcal A_2>0$ [Eq.~\eqref{f3Ia_ang_schur}]\\

\hline\hline
\end{tabular*}
\caption{\label{tab:f3Ia_reduction}
Reduction of the no-ghost and high-frequency Laplacian stability conditions for the $f_3$-Ia solution with $Q_e\beta_3\neq0$ and $P^2\neq Q_e^2$. 
On this background, $f\,,h\,,Z>0$ and $\phi'\neq0$. 
``Automatic'' indicates that the condition is satisfied by the properties of the model and its background solution. 
The four inequalities $\mathcal N_1>0$, $\mathcal N_2>0$, $\mathcal A_1>0$, and $\mathcal A_2>0$ must hold throughout the exterior region. 
}
\end{table*}
%

%%%%%%%%%%%%%%
\subsubsection{Stability conditions near the horizon and at spatial infinity}
\label{f3Ia_local_stability}
%%%%%%%%%%%%%%

We now examine the four inequalities summarized in Table~\ref{tab:f3Ia_reduction} near the horizon and at spatial infinity. 

The near-horizon solution of Ref.~\cite{Kitagawa:2026tcl} satisfies $Q_e^2+P^2=2\mu\Mpl^2r_h^2$ with $0<\mu<1$. 
In the time normalization used for that expansion, $f$ and $h$ have the same leading term, $(1-\mu)(r-r_h)/r_h$. 
The scalar-field derivative is $\phi'=2\beta_3(Q_e^2-P^2)/r_h^5+\mathcal O(r-r_h)$. 
Using the corresponding near-horizon expansions of the background fields through second order, we obtain 
\begin{align}
\mathcal N_i&=1+\frac{2(1-\mu)\beta_3^2(Q_e^2-P^2)}{r_h^6}+\mathcal O(r-r_h)\,,\qquad
\mathcal A_1=1+\frac{4(1-\mu)\beta_3^2(Q_e^2-P^2)}{r_h^6}+\mathcal O(r-r_h)\,,
\label{f3Ia_first_three_horizon}\\
\mathcal A_2&=\frac{\Mpl^6(1-\mu)^4}{16}\left[1+\frac{2\beta_3^2(Q_e^2-P^2)^2}{\Mpl^2r_h^8}\right]^{-1}(r-r_h)^4+\mathcal O\!\left((r-r_h)^5\right)\,, 
\label{f3Ia_A2_horizon}
\end{align}
where $i=1,2$.
Equation~\eqref{f3Ia_first_three_horizon} gives $\mathcal N_1(r_h)=\mathcal N_2(r_h)=[1+\mathcal A_1(r_h)]/2$.
The first three stability quantities $\mathcal N_1$, $\mathcal N_2$, and $\mathcal A_1$ therefore have strictly positive horizon limits if and only if $\mathcal A_1(r_h)>0$.
On the other hand, the leading-order coefficient in Eq.~\eqref{f3Ia_A2_horizon} is strictly positive for any finite $\beta_3$. 
Thus, the condition $\mathcal A_2>0$ is automatically satisfied sufficiently close to the horizon. 

For electric dominance ($Q_e^2>P^2$), we have $\mu\Mpl^2r_h^2-P^2>0$ and hence $\mathcal A_1(r_h)>0$ irrespective of the value of $\beta_3$. 
Therefore, all four stability conditions are automatically satisfied near the horizon. 
For magnetic dominance ($P^2>Q_e^2$), the condition $\mathcal A_1(r_h)>0$ is equivalent to 
\be
\beta_3^2<\frac{r_h^6}{4(1-\mu)(P^2-Q_e^2)}\,. 
\label{f3Ia_horizon_coupling_bound}
\ee
At fixed $\mu$ and $r_h$, the horizon relation fixes $Q_e^2+P^2$, so this upper bound decreases monotonically with increasing $P^2$. 
When Eq.~\eqref{f3Ia_horizon_coupling_bound} is satisfied, all four stability conditions hold sufficiently close to the horizon. 

We next consider spatial infinity. 
For the asymptotically flat background of Ref.~\cite{Kitagawa:2026tcl}, both metric functions behave as $1-2M/r+\mathcal O(r^{-2})$, where $M$ is the mass parameter in the asymptotic expansion. 
The scalar-field derivative behaves as $\phi'=2\beta_3(Q_e^2-P^2)/r^5+\mathcal O(r^{-6})$. 
The four stability quantities then behave as 
\begin{align}
{\cal N}_1&=1-\frac{16\beta_3^2(Q_e^2-P^2)}{r^6}+{\cal O}(r^{-7})\,,\qquad
{\cal N}_2=1+\frac{4\beta_3^2(Q_e^2-P^2)}{r^6}+{\cal O}(r^{-7})\,,\notag\\
{\cal A}_{1}&=1-\frac{20\beta_3^2(Q_e^2-P^2)}{r^6}+{\cal O}(r^{-7})\,,\qquad
\frac{{\cal A}_{2}}{\Mpl^6r^4}=\frac{1}{16}-\frac{M}{2r}+{\cal O}(r^{-2})\,.
\label{f3Ia_stab_infinity}
\end{align}
All four quantities are therefore positive at sufficiently large radii for any fixed finite values of the parameters, so spatial infinity imposes no additional restriction. 

%%%%%%%%%%%%%%
\subsubsection{Numerical examination}
\label{f3Ia_num_examination}
%%%%%%%%%%%%%%

%
\begin{figure*}[b]
\centering
\includegraphics[width=0.70\textwidth]{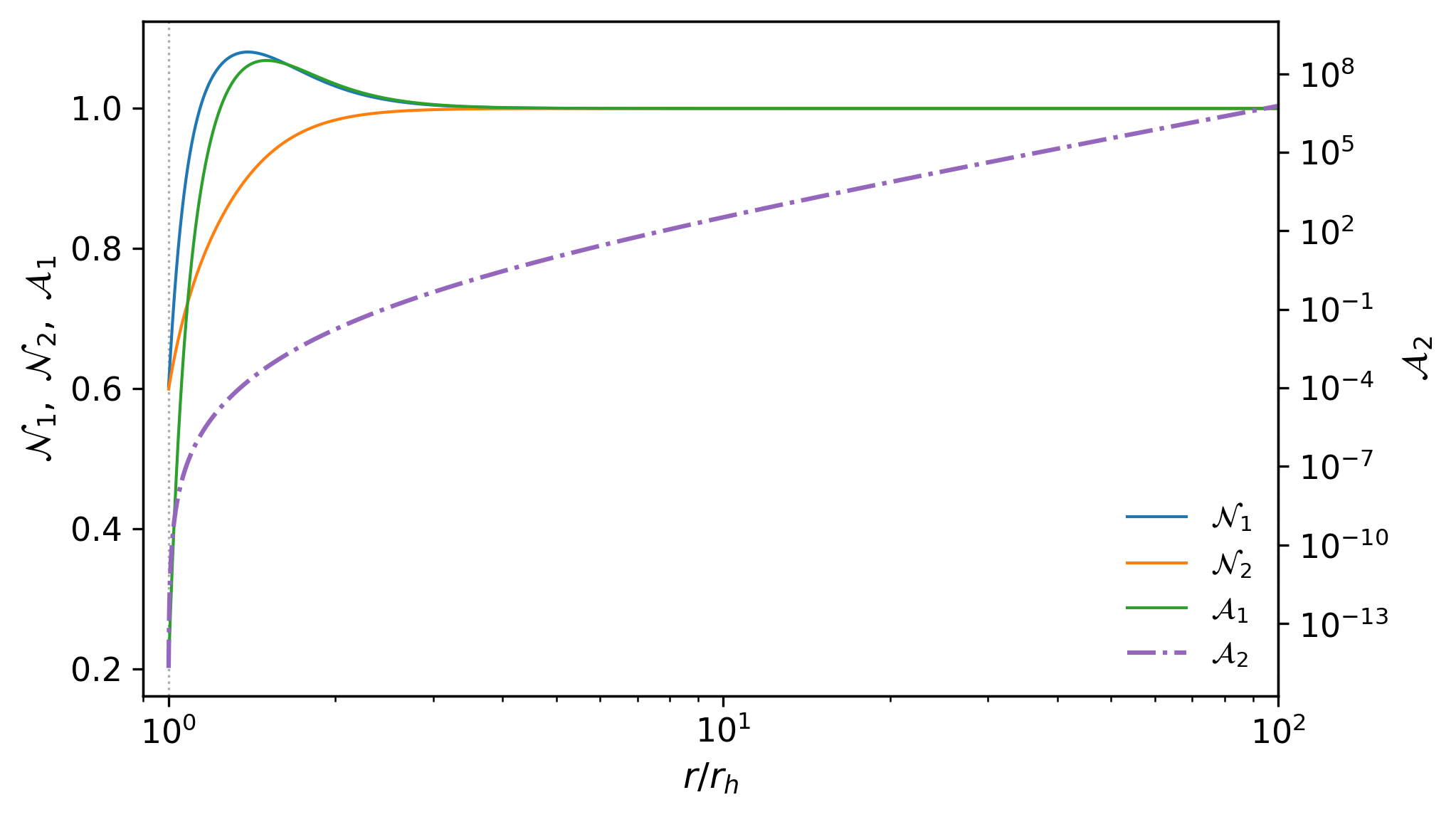}
\caption{
Radial profiles of the four stability quantities for the magnetically dominated $f_3$-Ia solution with $(\mu,p,z)=(0.54,0.9,0.81)$ and $\beta_3>0$. 
The background field equations~\eqref{E00back}--\eqref{Ephiback} are numerically integrated from $r/r_h=1.001$, with the initial metric functions taken from the second-order near-horizon expansions of Ref.~\cite{Kitagawa:2026tcl} and the initial values of $\phi'$ and $A_0'$ determined from the first integrals. 
The quantities are evaluated on the background normalized to $f\to1$ at spatial infinity. 
The left linear axis shows ${\cal N}_1$, ${\cal N}_2$, and ${\cal A}_1$, while the right logarithmic axis shows $\mathcal A_2$ in units of $\Mpl^6r_h^4$. 
}
\label{fig:f3Ia_four_conditions}
\end{figure*}

For the numerical analysis, we introduce the dimensionless charges $p=P/(\Mpl r_h)$ and $q=Q_e/(\Mpl r_h)$, in terms of which the horizon relation reads $p^2+q^2=2\mu$. 
We also introduce the dimensionless coupling parameter $z=\Mpl^2\beta_3^2/r_h^4$. 
We investigate the magnetically dominated solution with $(\mu,p,z)=(0.54,0.9,0.81)$ and choose $\beta_3>0$. 
For this solution, $(p^2,q^2)=(0.81,0.27)$ and hence $P^2/Q_e^2=3$, corresponding to magnetic dominance ($P^2>Q_e^2$). 
In these variables, Eq.~\eqref{f3Ia_horizon_coupling_bound} becomes $z<[4(1-\mu)(p^2-q^2)]^{-1}$, and the chosen value $z=0.81$ lies below this upper bound of approximately $1.00644$. 
The chosen coupling is thus non-negligible while satisfying the near-horizon stability bound. 
We evaluate the radial profiles to determine whether the conditions also hold at intermediate radii. 

Following Ref.~\cite{Kitagawa:2026tcl}, we construct the numerical background through two successive outward integrations.
At the initial radius $r/r_h=1.001$, we use the second-order near-horizon expansions for the metric functions and determine $\phi'$ and $A_0'$ from the first integrals of the scalar- and vector-field equations. 
From the first integration, we estimate the asymptotic value $f_\infty$ of $f$. 
To impose $f\to1$ at spatial infinity, we rescale the initial data according to $f\to f/f_\infty$ and $A_0'\to A_0'/\sqrt{f_\infty}$ and repeat the integration from the same radius. 

We numerically evaluate the four stability quantities in Eqs.~\eqref{f3Ia_ng1}, \eqref{f3Ia_ng2}, \eqref{f3Ia_ang2}, and \eqref{f3Ia_ang_schur} on the normalized background. 
Figure~\ref{fig:f3Ia_four_conditions} shows that all four quantities remain positive over the investigated interval $1.001\leq r/r_h\leq100$. 
At large radii, ${\cal N}_1$, ${\cal N}_2$, and ${\cal A}_1$ approach unity, while ${\cal A}_2/(\Mpl^6r_h^4)$ grows as
$(r/r_h)^4/16$ at leading order, consistent with Eq.~\eqref{f3Ia_stab_infinity}. 
This example shows that all four stability conditions can be satisfied over the examined exterior region even for a magnetically dominated configuration with a non-negligible cubic coupling.

%%%%%%%%%%%%%%
\subsection{Unstable model: \texorpdfstring{$g_3$}{g3}-Ia solution}
\label{g3Iasec}
%%%%%%%%%%%%%%

Following Ref.~\cite{Kitagawa:2026tcl}, we consider the $g_3$-Ia solution with $f_2=X+F$ and $g_3\equiv X\tilde f_3=\tilde\beta_3$, where $\tilde\beta_3$ is a constant coupling parameter and $f_3=f_4=\tilde f_4=0$. 
On the static and spherically symmetric background, the $\tilde f_3$ contribution to the radial action density is proportional to $P^2\sqrt{h/f}\,f'\phi'g_3/r^2$ and remains finite as $X\to0$ on the regular background. 
This shift-symmetric interaction supports scalar hair in the presence of a magnetic charge. 
We consider $P\tilde\beta_3\neq0$ and a regular exterior solution with $\phi'$ continuous from the horizon to spatial infinity. 

To establish the instability of this solution, it is sufficient to demonstrate a violation of a single necessary stability condition. 
We therefore focus on the scalar no-ghost condition in Eq.~\eqref{noghostconditions}, which also applies to the monopole sector by Eq.~\eqref{monopolenoghost}. 
Using the background metric equations~\eqref{E00back} and \eqref{E11back}, we obtain 
\begin{equation}
\frac{a_4}{b_4}\Sigma
=-\frac{\Mpl^2 f^{3/2}\sqrt h\,\phi'\left[(\Mpl^2r^8+6P^4\tilde\beta_3^2)\phi'+8\Mpl^2P^2\tilde\beta_3r^3\right]}{8(\Mpl^2r^3+P^2\tilde\beta_3\phi')^2}<0\,.
\label{g3Ia_scalar_noghost}
\end{equation}

We first examine this condition near the event horizon. 
In the near-horizon time normalization of Ref.~\cite{Kitagawa:2026tcl}, the $g_3$-Ia solution has $f=f^{(1)}(r-r_h)+\mathcal O((r-r_h)^2)$, $h=h^{(1)}(r-r_h)+\mathcal O((r-r_h)^2)$, and $\phi=\phi^{(0)}+\phi^{(1)}(r-r_h)+\mathcal O((r-r_h)^2)$, where $f^{(1)}=h^{(1)}=(1-\mu)/r_h$ with $0<\mu<1$. 
The scalar derivative satisfies $\phi'=\phi'(r_h)+\mathcal O(r-r_h)$, where 
\begin{equation}
\phi^{(1)}=\frac{2(3\mu-2)\Mpl^2\tilde\beta_3P^2r_h^3}{(\Mpl^2r_h^8+4P^4\tilde\beta_3^2)(1-\mu)}\,.
\label{g3Ia_phi_horizon}
\end{equation}
Substituting these expressions into Eq.~\eqref{g3Ia_scalar_noghost}, we obtain
\begin{equation}
\frac{a_4}{b_4}\Sigma=-\frac{\Mpl^2P^4\tilde\beta_3^2(1-\mu)^2(3\mu-2)\left[\Mpl^2r_h^8(2-\mu)+2P^4\tilde\beta_3^2(\mu+2)\right]
}{2r_h^2\left[\Mpl^2r_h^8(1-\mu)+2P^4\tilde\beta_3^2\mu\right]^2}(r-r_h)^2+\mathcal O((r-r_h)^3)\,.
\label{g3Ia_scalar_noghost_horizon}
\end{equation}
For $0<\mu<2/3$, the leading coefficient in Eq.~\eqref{g3Ia_scalar_noghost_horizon} is strictly positive, and hence the scalar no-ghost condition $(a_4/b_4)\Sigma<0$ is violated immediately outside the horizon. 
For $2/3\leq\mu<1$, Eq.~\eqref{g3Ia_phi_horizon} gives $\phi'(r_h)/\tilde\beta_3\geq0$, whereas $\phi'/\tilde\beta_3<0$ at large radii because $\phi'=-\phi_{[1]}/r^2+\mathcal O(r^{-3})$ with $\phi_{[1]}/\tilde\beta_3>0$~\cite{Kitagawa:2026tcl}.
For any finite radius $R>r_h$ with $\phi'(R)/\tilde\beta_3<0$, the intermediate value theorem ensures that $\phi'/\tilde\beta_3$ takes negative values arbitrarily close to zero in $(r_h,R)$.
Expanding Eq.~\eqref{g3Ia_scalar_noghost} to first order in $\phi'$ uniformly on $[r_h,R]$ gives 
\begin{equation}
\frac{a_4}{b_4}\Sigma
=f^{3/2}\sqrt h\left[
-\frac{P^2\tilde\beta_3}{r^3}\phi'
+\mathcal O\!\left((\phi')^2\right)
\right]\,.
\end{equation}
Thus, for every $0<\mu<1$, the regular $g_3$-Ia solution exhibits a scalar ghost somewhere outside the horizon.
This instability persists for arbitrarily small nonzero $\tilde\beta_3$ along the branch approaching the dyonic Reissner--Nordstr\"om solution. 

%%%%%%%%%%%%%%%%%%%%%%%%%%%%%%
\section{Conclusions}
\label{concsec}
%%%%%%%%%%%%%%%%%%%%%%%%%%%%%%

We have developed a general framework for linear perturbations of static and spherically symmetric dyonic black holes with scalar hair in $U(1)$ gauge-invariant SVT theories including the quadratic, cubic, and quartic interaction sectors. 
In Sec.~\ref{backsec}, we imposed Eq.~\eqref{f4condition} on the quartic coupling functions to ensure second-order field equations. 
Since the magnetic charge and the interactions involving the dual field strength generically couple the conventional odd- and even-parity perturbations, we treated the two sectors simultaneously in Sec.~\ref{pertsec}. 
We combined coordinate and $U(1)$ gauge transformations to preserve the spherical-harmonic decomposition in the monopole background and derived the quadratic action. 

In Sec.~\ref{lgeq2}, we introduced the auxiliary variables $\chi$ and $V$ and eliminated the six nondynamical perturbations for $\ell\geq2$. 
The resulting reduced action given in Eq.~\eqref{reducedaction} contains five propagating degrees of freedom, corresponding to one scalar, two vector, and two tensor modes. 
By applying a nonsingular congruence transformation to the kinetic matrix, we derived the five no-ghost conditions summarized in Eq.~\eqref{noghostconditions}. 
The diagonalization of the kinetic matrix does not, in general, decouple the full perturbation system.
In the short-wavelength limit at fixed $\ell$, the radial dispersion relation yields two doubly degenerate branches of tensor and vector type, given in Eqs.~\eqref{cr12} and \eqref{cr34}, and a scalar-type branch, given in Eq.~\eqref{crphi}. 
Once the no-ghost conditions are imposed, the squared propagation speeds of the tensor- and vector-type branches are automatically positive. 
The scalar radial condition~\eqref{scalarRadialCondition} is therefore the sole additional radial Laplacian stability condition.
For angular propagation in the large-$L$ limit, the $f_3$ or $f_4$ interaction can make a null direction of the leading-order kinetic terms vary with radius.
In this case, treating the original perturbation amplitudes as radially constant can omit leading-order contributions to the angular dispersion relation. 
By changing the perturbation basis before taking the large-$\ell$ limit, we retained these contributions and showed that they can modify one of the five angular Laplacian stability conditions. 
Under the no-ghost conditions on the regular nondegenerate branch, positivity of all five squared angular propagation speeds is equivalent to the negative-definiteness conditions in Eq.~\eqref{angularmatrixconditions}, which reduce to the five inequalities in Eq.~\eqref{angularconditions}. 
Together with the no-ghost and scalar radial conditions, these inequalities give the local no-ghost and high-frequency radial and angular Laplacian stability conditions summarized in Eq.~\eqref{allstabilityconditions}.

We analyzed the dipole and monopole sectors separately in Secs.~\ref{dipole} and \ref{monopole}, respectively. 
The dipole sector ($\ell=1$) contains one scalar and two vector propagating degrees of freedom, while the monopole sector ($\ell=0$) contains only one scalar propagating degree of freedom.  
After separating the contributions fixed by integration constants, we find that the no-ghost and radial Laplacian stability conditions in both sectors reduce to subsets of the conditions obtained for $\ell\geq2$.

In Sec.~\ref{appsec}, we applied the general stability conditions to the asymptotically flat $f_3$-Ia and $g_3$-Ia solutions arising from shift-symmetric cubic SVT interactions.
For the regular $f_3$-Ia branch considered here, the conditions reduce to four inequalities, comprising two no-ghost and two angular Laplacian stability conditions, as shown in Table~\ref{tab:f3Ia_reduction}. 
Sufficiently close to the horizon, all four inequalities automatically hold in the electrically dominated case, whereas in the magnetically dominated case they hold when $\beta_3^2$ lies below the upper bound in Eq.~\eqref{f3Ia_horizon_coupling_bound} obtained from $\mathcal A_1(r_h)>0$. 
At fixed $\mu$ and $r_h$, this upper bound decreases monotonically with increasing magnetic charge squared.
In both charge regimes, all four inequalities hold at sufficiently large radii for any fixed finite coupling. 
The representative case with $(\mu,p,z)=(0.54,0.9,0.81)$ and $\beta_3>0$ satisfies this upper bound, and we numerically verified all four local stability conditions over $1.001\leq r/r_h\leq100$, as shown in Fig.~\ref{fig:f3Ia_four_conditions}. 
On the other hand, we found that the regular $g_3$-Ia branch with $P\tilde\beta_3\neq0$ exhibits a scalar ghost somewhere outside the horizon for every $0<\mu<1$. 
The scalar no-ghost condition is inevitably violated immediately outside the horizon for $0<\mu<2/3$ and in a finite exterior interval for $2/3\leq\mu<1$. 
This instability persists for arbitrarily small nonzero $\tilde\beta_3$ along the branch approaching the dyonic Reissner--Nordstr\"om solution. 

The conditions derived in this paper are local criteria for the absence of ghosts and high-frequency radial and angular Laplacian instabilities on a regular nondegenerate branch of the static exterior region. 
A full mode-stability analysis of the $f_3$-Ia solution requires studying the coupled perturbation equations with appropriate boundary conditions at the horizon and spatial infinity. 
Applying the local stability conditions to other dyonic hairy BH solutions classified in Ref.~\cite{Kitagawa:2026tcl} would help identify further candidates for such an analysis. 
For branches found to be stable, their quasinormal-mode spectra could clarify how magnetic charge and scalar hair affect the gravitational-wave ringdown. 
It is also of interest to investigate whether such stable solutions can be used to study test-particle motion and collisions near the horizon, building on the analysis of neutral particle collisions around dilatonic BHs~\cite{Tsukamoto:2024asy}. 
For minimally coupled light, a null-geodesic analysis could quantify changes in the photon-sphere and shadow radii.
Lensing-ring calculations could then help assess how these changes would be reflected in observable ring sizes~\cite{Tsukamoto:2024gkz}. 
Fully nonlinear numerical-relativity simulations of dyonic binary BH mergers, by extending the approach used for electrically charged binaries in Einstein--Maxwell--dilaton theory~\cite{Tomie:2026bcq}, could give another way to confront the stable solutions with observations. 
Comparisons with Einstein--Maxwell binaries at matched masses and charges would help quantify the effects of the cubic and quartic SVT interactions on the inspiral and merger waveforms. 

%%%%%%%%%%%%%%%%%%%%%%%%%%%%%
\section*{Acknowledgements} 
S. N. is supported by JST SPRING, Grant Number JPMJSP2151. R. K. is supported by the Grant-in-Aid for Scientific Research (C) of the JSPS No.~23K03421. 
%%%%%%%%%%%%%%%%%%%%%%%%%%%%%

%%%%%%%%%%%%%%%%%%%%%%%%%%%%%
\section*{AI Use Disclosure}
The authors used OpenAI's ChatGPT and Codex (GPT-5.6, GPT-6, GPT-6.1, and GPT-6.2) to help simplify the coefficients in the quadratic action for perturbations and the matrix elements of the reduced action. 
These tools also assisted in identifying field transformations that diagonalize the kinetic matrix and in reproducing the effective matrices for angular propagation. 
The authors also used them to reassess the derivation of the angular propagation speeds, develop code for the calculations, and revise the manuscript. 
The authors directed the use of these tools, critically reviewed the outputs used in this work, and verified the final expressions, derivations, and results.
The authors take full responsibility for the scientific content and conclusions of this work.
%%%%%%%%%%%%%%%%%%%%%%%%%%%%%

\appendix

%%%%%%%%%%%%%%%%%%%%%%%%%%%%
\section{Coefficients in the second-order action}
\label{coeffsec}
%%%%%%%%%%%%%%%%%%%%%%%%%%%%

The coefficients entering the second-order action are listed below. 
The interaction functions are differentiated with respect to their arguments before the background expressions in Eq.~\eqref{backinvariants} are substituted.
Partial derivatives of the currents and of the left-hand sides of the background equations in Sec.~\ref{backsec} are taken after this substitution and before imposing those equations. 
\begin{align}
&\tilde\alpha_1=\frac{Pm_{16}}{2r^2}\,,\quad 
\alpha_1=\frac{a_4}{2f}\,,\quad 
\alpha_2=\frac{v_6}{4}\,,\quad 
\alpha_3=\frac{rf'-2f}{fr}\alpha_2+\frac{v_{10}A_0'}{f}\,,\quad 
\alpha_4=v_9\,,\quad 
\alpha_5=v_{10}\,,\nonumber\\
&\alpha_6=-fh\alpha_7-\frac{h^{5/2}\phi'^2A_0'^2}{\sqrt f\,r^2}f_{4,X}\,,\quad 
\alpha_7=\frac{\Mpl^2}{4r^2\sqrt{fh}}-\frac{\sqrt h\,A_0'^2}{r^2f^{3/2}}f_4\,,\quad 
\alpha_8=\frac4{r^2}\left(\sqrt{\frac hf}A_0'f_4\right)'\,,\nonumber\\
&\alpha_9=-\frac{\sqrt{f/h}}{2r^2}f_{2,F}+\frac{PA_0'}{r^4}f_{2,F\tilde F}+\frac{P^2\sqrt{f/h}}{2r^6}f_{2,FF}+\frac{\sqrt{h/f}A_0'^2}{2r^2}f_{2,\tilde F\tilde F}
-\frac{\sqrt{fh}}{2r^2}\left[2\phi''+\left(\frac{h'}h+\frac{f'}f\right)\phi'\right]f_3\nonumber\\*
&+\frac2{r^2}\left(\sqrt{\frac hf}f'\right)'f_4-\frac{\sqrt{h/f}\,\phi'f'(2h\phi''+h'\phi')}{r^2}f_{4,X}-\frac{h^{3/2}\phi'^3f'}{2\sqrt f\,r^2}\tilde f_3\,,\quad 
\alpha_{10}=\frac{P^2v_{10}}{r^4}\,,\quad 
\alpha_{11}=\frac{P^2v_9}{r^4}\,,\quad 
\alpha_{12}=\frac{Pm_5}{r^2}\,,\nonumber\\
&a_{1}=-fhc_1\,,\quad 
a_2=\frac{4r^2hf\alpha_7}{\phi'}-2rha_6+\frac12A_0'v_4-\frac{2f}{\phi'}\left(\frac{ra_4}f\right)'
-\sqrt h\,\phi'\left(\frac{f\sqrt h\,c_1}{\phi'}\right)'\,,\quad 
a_{3}=-\frac12fb_4\,,\nonumber\\
&a_4=\frac12\sqrt{fh}\,\Mpl^2+\frac{2\sqrt{fh}\,P^2}{r^4}f_4\,,\quad 
a_5=\left[a_2+(fhc_1)'-\frac12A_0'v_4\right]'+\frac12A_0'v_5\,,\nonumber\\
&a_6=\frac{2rf\alpha_7}{\phi'}-\frac{\sqrt{f/h}}{r\phi'}\left(\frac{ra_4}{\sqrt{fh}}\right)'-\frac{A_0'v_6}{4h\phi'}-\frac{fPm_{16}}{2h\phi'r^2}\,,\quad 
a_7=a_3'+\frac12A_0'v_3\,,\quad 
a_{8}=-\frac{a_4}{2h}\,,\nonumber\\
&a_9=2rfh\alpha_7+\frac{h'a_4}{2h}-\phi'h a_6\,,\quad 
b_1=\frac{a_4}{2f}\,,\quad 
b_2=2hc_1\,,\quad 
b_3=\frac{2ra_4}{h\phi'}\left(\frac hf\right)'-\frac{2\sqrt h\,c_1}{\phi'}(\sqrt h\,\phi')'-\frac{rA_0'v_6}{f\phi'}-\frac{2Pm_{16}}{r\phi'}\,,\nonumber\\
&b_{4}=\frac{2ra_4}{f}-\phi'hc_1\,,\quad 
b_5=-\frac{a_4}{f}\,,\quad
c_1=\frac{\partial_{\phi''}{\cal E}_{00}}{2fh\sqrt{fh}}\,,\quad 
c_2=\frac{\partial_{\phi'}{\cal E}_{11}}{2\sqrt{fh}}\,,\quad 
c_{3}=\frac{\partial_\phi{\cal E}_{11}}{2\sqrt{fh}}\,,\quad 
c_4=\frac{d_2}{2h}\,,\nonumber\\
&c_5=2r\alpha_6-\frac{f'a_4}{2f}-\frac12v_6A_0'-\frac12d_2\phi'\,,\quad
c_6=-\frac r2c_5+\frac18f'b_4-\frac14\phi'c_2-\frac14A_0'v_3\,,\quad 
d_{1}=\frac{a_4}{2f}\,,\nonumber\\
&d_2=\sqrt{\frac hf}\left[\left(hA_0'^2-\frac{fP^2}{r^4}\right)f_3-h^2A_0'^2\phi'^2f_{3,X}
+\left(\frac{12h^2A_0'^2\phi'}r-\frac{2h\phi'P^2f'}{r^4}\right)f_{4,X}\right]\,,\nonumber\\
&d_3=\frac{(2rh'-4h+4)\alpha_6}{h\phi'}-\frac{ra_4}{\phi'\sqrt{fh}}\left(\sqrt{\frac hf}\frac{f'}r\right)'-\frac{d_2}{\sqrt h\,\phi'}(\sqrt h\,\phi')'\nonumber\\*
&-\frac{v_6}{\phi'}\left[\frac r{\sqrt h}\left(\frac{\sqrt h\,A_0'}r\right)'+\frac{f'A_0'}{4f}\right]-\frac{2(hr^4A_0'^2+fP^2)v_{10}}{fr^4h\phi'}+\frac{f'Pm_{16}}{2r^2\phi'}\,,\quad 
d_{4}=-2\alpha_6+\frac{P^2v_{10}}{r^4}\,,\nonumber\\
&e_1=\frac{2a_2-4rha_6-A_0'v_4+fh'c_1}{2fh\phi'}+\frac2{\sqrt{fh}\,\phi'}\left(\sqrt{fh}\,c_1\right)'\,,\quad 
e_{2}=\frac{hf'c_1}{2\phi'}-\frac{c_2}{\phi'}-\frac{rd_2}{\phi'}-\frac{A_0'v_4}{2\phi'}\,,\quad 
e_3=-\frac12\partial_\phi{\cal E}_{\phi}\,,\nonumber\\
&e_{4}=\frac{(-2 h' r+6 h-2) \alpha_{6}}{h^2 \phi'^2}\nonumber\\*
&+\frac{(2 r^4 h (f' h r-f) A_0'^3-((-h' r-8 h+2) f^2+r f' (h' r+7 h) f-f'^2 r^2 h) P^2 A_0'-2 P^2 r f h A_0'' (f' r-f)) \alpha_{7}}{h (h r^4 A_0'^2+f P^2) A_0' \phi'^2}\nonumber\\*
&+\frac{(-(3f'r-2f) A_0'^3 r^4 h^2+(r^5 f h' A_0'^3-P^2 (r^2 f'^2-6 r f' f+6 f^2) A_0'+2 P^2 r f A_0'' (f' r-f)) h+f' f A_0' h' P^2 r^2) a_{4}}{2 h^2 r^2 (h r^4 A_0'^2+f P^2) A_0' \phi'^2 f}\nonumber\\*
&+\frac{(h' \phi'+h \phi'') c_{4}}{h \phi'^2}+\frac{(P^2 (h' r-2 h) f^2-r (-2 r^4 A_0' A_0'' h^2+P^2 r f' h'-3 P^2 f' h) f-4 A_0'^2 f' h^2 r^5-f'^2 h P^2 r^2) v_{6}}{8 f \phi'^2 A_0' h^3 r^5}\nonumber\\*
&+\frac{(-2 h r^4 A_0'^2-P^2 (f' r-3 f)) v_{9}}{2 h r^4 \phi'^2}+\frac{(-2 h r^4 A_0'^2-r P^2 f'+3 f P^2) v_{10}}{2 r^4 h^2 f \phi'^2} +\frac{(-4 h r^4 A_0'^2-P^2 (f' r-f)) v_{13}}{4 r^4 h A_0' \phi'}\nonumber\\*
&-\frac{(f' r-2 f) P m_{16}}{2 h r^3 \phi'^2}+\frac{2 r \alpha_{6}'}{h \phi'^2}+\frac{c_{4}'}{\phi'}+\frac{(h r^4 A_0'^2+P^2 (f' r-f)) v_{6}'}{4 h^2 r^4 \phi'^2 A_0'}+\frac{f P m_{16}'}{2 h r^2 \phi'^2}\,,\quad 
v_1=\frac12\partial_{A_0'}J_A\,,\quad 
v_{2}=v_1A_0'\,,\nonumber\\
&v_3=-\frac12\phi'v_4-v_1A_0'-rv_6\,,\quad 
v_4=\partial_{\phi'}J_A\,,\quad 
v_5=\partial_\phi J_A\,,\quad 
v_6=\frac{2A_0'h^{3/2}}{r\sqrt f}\left(r\phi'f_3-4f_4+4h\phi'^2f_{4,X}\right)\,,\quad 
v_{7}=\frac14A_0'^2v_1\,,\nonumber\\
&v_8=\frac{(rf'-2f)v_6}{2rf}+\frac{2v_{10}A_0'}{f}\,,\quad 
v_9=\frac{(r\sqrt h\,\phi')'f_3+h^{3/2}\phi'^3\tilde f_3-4(\sqrt h\,f_4)'+4\sqrt h\,\phi'f_{4,\phi}}{r\sqrt f}+\frac{f_{2,F}}{2\sqrt{fh}}\,,\nonumber\\
&v_{10}=-\frac{(rf'+2f)h^{3/2}\phi'}{2r\sqrt f}f_3+\frac{2h^{3/2}f'}{r\sqrt f}(f_4-h\phi'^2f_{4,X})-\frac12\sqrt{fh}(f_{2,F}-2h\phi'^2f_{2,Y})\,,\quad 
v_{11}=-\frac12v_6\,,\quad 
v_{12}=\frac{v_6}{2h}\,,\nonumber\\
&v_{13}=\frac{\sqrt{f/h}}{r\phi'}\left(\frac{rv_6}{\sqrt{fh}}\right)'+\frac2{\phi'}\left[r\alpha_8-A_0'\left(v_9+\frac{v_{10}}{fh}\right)\right]\,,\quad 
m_1=-\frac{\partial_P{\cal E}_{00}}{2\sqrt{fh}}\,,\quad 
m_2=\frac{\partial_P{\cal E}_{11}}{2\sqrt{fh}}\,,\quad 
m_{3}=\frac{2Pv_{10}}{r^2f}\,,\nonumber\\
&m_{4}=-\frac{2 P f v_{9}}{r^2 A_0'}+\frac{2 m_{1}}{A_0'}+\frac{(-f' r-2 f) m_{16}}{A_0' r}-\frac{2 f m_{16}'}{A_0'}\,,\quad m_{5}=\left(f_{2,\tilde F}\right)'\,,\quad 
m_{6}=\frac{2Pv_9}{r^2}+\frac{2m_{16}}{r}\,,\quad 
m_7=\frac{2Pv_{10}}{r^2}\,,\nonumber\\
&m_8=m_9+\partial_PJ_\phi+\frac{2P\sqrt{fh}}{r^2}\left(\phi'f_{2,Y}-\frac{f_3}r\right)
+\frac{Ph^{3/2}\phi'f'}{r^2\sqrt f}\left(\phi'\tilde f_3-\frac4r f_{4,X}\right)\,,\quad 
m_{9}=\frac{P v_{13} f}{r^2 A_0'}\,,\quad 
m_{10}=m_8'-\partial_P{\cal E}_\phi\,,\nonumber\\
&m_{11}=\frac{Pv_{13}}{r^2}\,,\quad 
m_{12}=fm_{16}\,,\quad 
m_{13}=-m_{16}\,,\quad 
m_{14}=-\frac{Pv_6}{2r^2}\,,\quad 
m_{15}=\frac{Pv_6}{2r^2h}\,,\nonumber\\
&m_{16}=-\frac P{r^2}\sqrt{\frac hf}\left(\phi'f_3+h\phi'^3\tilde f_3+4\phi'f_{4,\phi}-\frac{12}r f_4\right)\,,\quad 
m_{17}=\frac{Pv_6}{4r^2}\,,\quad 
m_{18}=\frac12m_{16}\,,\quad 
m_{19}=-\frac{3Pv_6}{4\phi'r^2h}-\frac{A_0'm_{16}}{2\phi'}\,,\nonumber\\
&m_{20}=\frac{Pv_6}{2r^2}\,,\quad 
m_{21}=-\frac{4m_{18}}{r}\,,\quad 
m_{22}=\frac{(rf'-2f)Pv_6}{2fr^3}\,.
\end{align}
%

%%%%%%%%%%%%%%%%%%%%%%%%%%%%
\section{Explicit transformations of the kinetic matrix}
\label{app:Ktransformation}
%%%%%%%%%%%%%%%%%%%%%%%%%%%%

In this appendix, we give the explicit field transformations used to diagonalize the kinetic matrix in Sec.~\ref{noghostsec}.  
This also clarifies the relation between the original perturbations and the variables in the diagonal kinetic basis. 
We define 
\be
\vec{\mathcal X}\equiv\left(\psi,\delta\phi,V,\chi,\delta A\right)^{\rm T}
=T\,\widetilde{\vec{\mathcal X}}\,,\qquad
T\equiv T_{43}T_\psi T_3T_5P_{\rm red}T_{\rm last}\,.
\label{eq:appB_totalT}
\ee
The individual transformations can then be written compactly as 
\begin{align}
T_{43}&=I+\tau_{43}E_{43}\,,\quad 
T_\psi=I+\tau_{12}E_{12}+\tau_{15}E_{15}\,,\quad
T_3=I+\tau_{32}E_{32}+\tau_{35}E_{35}\,,\nonumber\\
T_5&=I+\tau_{51}E_{51}\,,\quad 
T_{\rm last}=I+\tau^{({\rm l})}_{35}E_{35}+\tau^{({\rm l})}_{45}E_{45}\,,
\label{eq:appB_Tfactors}
\end{align}
where $I$ is the $5\times5$ identity matrix and $E_{ij}$ denotes the matrix with $(E_{ij})_{kl}=\delta_{ik}\delta_{jl}$. 
For simplicity, the common radial argument of the background-dependent coefficients is suppressed below. 
The nonvanishing coefficients are 
\begin{align}
\tau_{43}&=-\frac{2v_1fP}{r^2a_4L}\,,\quad 
\tau_{12}=-\frac{b_3}{b_4}+\frac{2La_4c_1}{fb_4^2}\,,\quad 
\tau_{15}=\frac{2Lm_{16}}{b_4}\,,\quad 
\tau_{32}=\frac{Lv_6(b_4f-2ra_4)}{2h\phi'fb_4v_1}\,,\nonumber\\
\tau_{35}&=-\frac{Lm_{16}v_6f}{4v_1a_4}\,,\quad 
\tau_{51}=\frac{P\mathcal K_2}{Lb_4r^2}\,,\quad 
\tau^{({\rm l})}_{45}=-\frac{\phi'\mathcal K_2}{2b_4r}\,,\quad 
\tau^{({\rm l})}_{35}=-\frac{b_4f}{4a_4v_1}
\left(v_6-\frac{A_0'\Delta_V\mathcal K_2}{2f^2b_4^2}\right)\,,
\label{eq:appB_tau1}
\end{align}
where $\mathcal K_2$ and $\Delta_V$ are defined in Eq.~\eqref{basicKdefs}. 
The permutation applied before the final triangular transformation is 
\begin{equation}
P_{\rm red}=
\begin{pmatrix}
0&0&0&0&1\\
0&0&0&1&0\\
0&0&1&0&0\\
1&0&0&0&0\\
0&1&0&0&0
\end{pmatrix}\,.
\label{eq:appB_Pred}
\end{equation}
Each factor listed in Eq.~\eqref{eq:appB_Tfactors} has the form $I+N$, where $N^2=0$, and thus has inverse $I-N$. 
Since $P_{\rm red}$ is a permutation matrix, the full transformation $T$ is nonsingular wherever its coefficients are regular. 

The variables in the diagonal kinetic basis are 
\begin{equation}
\widetilde{\vec{\mathcal X}}
=
\left(\widehat{\chi},\widehat{\delta A},\widehat V\,,
\widehat{\delta\phi},\widehat\psi\right)^{\rm T}\,.
\label{eq:appB_tildeX}
\end{equation}
Applying $T^{-1}$ to $\vec{\mathcal X}$ in Eq.~\eqref{eq:appB_totalT} gives 
\begin{align}
\widehat\psi&=\psi-\tau_{12}\delta\phi-\tau_{15}\delta A\,,\qquad
\widehat{\chi}=\chi-\tau_{43}V\,,\qquad 
\widehat{\delta A}=\delta A-\tau_{51}\widehat\psi\,,
\notag\\
\widehat V&=V-\tau_{32}\delta\phi-\tau_{35}\delta A-\tau_{35}^{({\rm l})}\widehat\psi\,,\qquad 
\widehat{\delta\phi}=\delta\phi-\tau_{45}^{({\rm l})}\widehat\psi\,. 
\label{eq:appB_combinations}
\end{align}
Thus, the variables associated with the diagonal kinetic terms are in general nontrivial linear combinations of the original perturbations. 

We apply the congruence transformations to $\bm K$ in the order in which the factors appear in Eq.~\eqref{eq:appB_totalT}. 
Using the background equations, we obtain 
\begin{equation}
\widetilde{\bm K}=T^{\rm T}{\bm K}T
={\rm diag}\left(k_1,k_2,k_3,k_4,k_5
\right)\,, 
\label{eq:appB_Kdiag}
\end{equation}
where the diagonal components are given in Eq.~\eqref{kdiag}. 
Since $T$ is nonsingular, Sylvester's law of inertia guarantees that ${\bm K}$ and $\widetilde{\bm K}$ have the same numbers of positive and negative eigenvalues. 
The no-ghost conditions can therefore be expressed as $k_{i}>0$ for $i=1,\ldots,5$.

For the dipole sector ($\ell=1$, $L=2$) discussed in Sec.~\ref{dipole}, Eq.~\eqref{chisol_dip} with $C_{\rm dip}=0$ gives $\widehat\chi=0$, while the gauge condition $\delta\phi=0$ gives $\widehat{\delta\phi}=-\tau_{45}^{({\rm l})}\widehat\psi$ in Eq.~\eqref{eq:appB_combinations}.
The remaining relations in Eq.~\eqref{eq:appB_combinations} yield
\begin{equation}
\vec{\mathcal X}_{\rm dip}
=T_{\rm dip}\widetilde{\vec{\mathcal X}}_{\rm dip}\,,\qquad
\widetilde{\vec{\mathcal X}}_{\rm dip}
=(\widehat\psi,\widehat V,\widehat{\delta A})^{\rm T}\,,
\end{equation}
where
\begin{equation}
T_{\rm dip}=
\left.
\begin{pmatrix}
1+\tau_{15}\tau_{51}&0&\tau_{15}\\
\tau_{35}^{({\rm l})}+\tau_{35}\tau_{51}&1&\tau_{35}\\
\tau_{51}&0&1
\end{pmatrix}
\right|_{L=2}\,.
\label{eq:Tdip}
\end{equation}
This transformation satisfies $\det T_{\rm dip}=1$ and diagonalizes the dipole kinetic matrix as
\begin{equation}
T_{\rm dip}^{\rm T}\bm K_{\rm dip}T_{\rm dip}
=\left.{\rm diag}\left(
(\tau_{45}^{({\rm l})})^2k_4,k_3,k_2
\right)\right|_{L=2}\,.
\end{equation}
Since $\tau_{45}^{({\rm l})}\neq0$ on the regular branch, positivity of these coefficients gives the three no-ghost conditions in Eq.~\eqref{dipolenoghost}.

At fixed $\ell$, the matrix components of $T$ depend only on $r$, so that we obtain $\dot{\vec{\mathcal X}}=T\,\partial_t\widetilde{\vec{\mathcal X}}$ for the time derivative but $\vec{\mathcal X}'=T\widetilde{\vec{\mathcal X}}'+T'\widetilde{\vec{\mathcal X}}$ for the radial derivative.
The principal radial-gradient matrix transforms as $\bm G\to T^{\rm T}\bm G T$, and the terms involving $T'$ contain at most one radial derivative of $\widetilde{\vec{\mathcal X}}$.
Thus, the perturbations can remain coupled even in the diagonal kinetic basis.

%%%%%%%%%%%%%%%%%%%%%%%%%%%%
\section{Technical details of the angular eikonal analysis}
\label{app:angulareikonal}
%%%%%%%%%%%%%%%%%%%%%%%%%%%%

In this Appendix, we derive the angular dispersion relation~\eqref{angulardispersion} from the reduced action~\eqref{reducedaction} and obtain the angular stability conditions~\eqref{angularconditions}.

In the basis~\eqref{dynvariables}, the components of $\bm K$ and $\bm M/L$ have the same power counting as
\be
K_{ij}=L^{p_{ij}}\left[K_{ij}^{[0]}+\frac{K_{ij}^{[1]}}{L}+\mathcal O(L^{-2})\right]\,,\qquad
\frac{M_{ij}}{L}=L^{p_{ij}}\left[M_{ij}^{[0]}+\frac{M_{ij}^{[1]}}{L}+\mathcal O(L^{-2})\right]\,,
\label{largeLexpansions}
\ee
with 
\be
\renewcommand{\arraystretch}{1.2}
\begin{array}{|c||@{\qquad}l|}
\hline
p_{ij} & (i,j)\text{ with }i\leq j\\
\hline\hline
-1 & (1,1), (1,2), (1,3), (1,4), (2,3), (3,3), (3,4)\\
\hline
0 & (1,5), (2,2), (2,4), (2,5), (3,5), (4,4), (4,5)\\
\hline
+1 & (5,5)\\
\hline
\end{array}
\ee
where, for $i>j$, we set $p_{ij}=p_{ji}$. 
The superscripts $[0]$ and $[1]$ label the coefficients at the two orders shown for each component, and $K_{14}$, $K_{24}$, and $K_{45}$ vanish identically. 
For later use, we define 
\be
u\equiv\frac14v_6fb_4\,,\qquad w\equiv a_4v_1\,.
\label{uwdef}
\ee
The leading coefficients obey
\be
K_{11}^{[0]}=\left(\frac{u}{w}\right)^2K_{33}^{[0]}\,,\quad
K_{13}^{[0]}=\frac{u}{w}K_{33}^{[0]}\,,\quad
K_{15}^{[0]}=\frac{u}{w}K_{35}^{[0]}\,,\quad
M_{11}^{[0]}=\left(\frac{u}{w}\right)^2M_{33}^{[0]}\,,\quad
M_{13}^{[0]}=\frac{u}{w}M_{33}^{[0]}\,,\quad
M_{15}^{[0]}=\frac{u}{w}M_{35}^{[0]}\,.
\label{angularrankrelations}
\ee
The first two relations in Eq.~\eqref{angularrankrelations} imply that the leading-order kinetic terms involving $\psi$ and $V$ can be written as
\be
\frac{K_{33}^{[0]}}{L}
\left(\dot V+\frac{u}{w}\dot\psi\right)^2\,.
\label{angularleadingkinetic}
\ee
Hence, the leading-order kinetic term vanishes along the direction $V=-(u/w)\psi$. 
To account for all five dynamical degrees of freedom, we therefore need to retain the first subleading terms in the large-$L$ expansion. 
At this order, we must also examine the contributions from $\bm G$ and $\bm S$. 
To perform a consistent eikonal analysis, we adopt a new basis that includes the direction along which the leading-order kinetic term vanishes. 
Since the ratio $u/w$ generally depends on $r$, this direction is itself radially dependent, implying that the radial derivatives of the amplitudes of $\psi$ and $V$ along this direction cannot simultaneously be set to zero in the original basis. 

We introduce $\bm e_\psi,\bm e_\phi,\bm e_V,\bm e_\chi,\bm e_A$ as the coordinate basis vectors associated with $\vec{\mathcal X}$ in Eq.~\eqref{dynvariables}. 
Taking $w\bm e_\psi-u\bm e_V$ as one of the new basis vectors, we construct the basis matrices $N_i$ and the corresponding rescaling matrices $D_i$ as 
\be
N_2=(\bm e_V,\bm e_A)\,,\qquad
D_2=\operatorname{diag}(L^{1/2},L^{-1/2})\,,\qquad
N_3=(\bm e_\chi,\bm e_\phi,w\bm e_\psi-u\bm e_V)\,,\qquad
D_3=\operatorname{diag}(1,1,L)\,.
\label{angularND}
\ee
The basis is chosen such that the leading-order kinetic term vanishes along $w\bm e_\psi-u\bm e_V$. 
The rescaling matrices $D_i$ are chosen such that the kinetic coefficients along all five basis directions are of order unity in the large-$L$ limit. 
We define the transformed perturbation variables $\vec{\mathcal Y}$ through 
\be
\vec{\mathcal X}=T_\Omega\vec{\mathcal Y}\,,\qquad
T_\Omega=(N_2D_2,N_3D_3)\,.
\label{angulartransformation}
\ee
Since $\det T_\Omega=wL$ and $w=a_4v_1\neq0$ on the regular branch, this transformation is nonsingular for finite $L>0$, and the new perturbation variables are uniquely determined by $\vec{\mathcal Y}=T_\Omega^{-1}\vec{\mathcal X}$. 

As $T_\Omega$ depends on $r$ but not on $t$, we have $\dot{\vec{\mathcal X}}=T_\Omega\dot{\vec{\mathcal Y}}$ and $\vec{\mathcal X}'=T_\Omega\vec{\mathcal Y}'+T_\Omega'\vec{\mathcal Y}$. 
Substituting these relations into the reduced action~\eqref{reducedaction} and integrating by parts with respect to $r$, we obtain the reduced action in the transformed basis as
\be
S_{\ell\geq2}^{(2)}=\sum_{\ell\geq2}\int\mathrm{d}t\,\mathrm{d}r
\left[
\dot{\vec{\mathcal Y}}^{\,{\rm T}}\bm K_\Omega\dot{\vec{\mathcal Y}}
+\vec{\mathcal Y}'^{\,{\rm T}}\bm G_\Omega\vec{\mathcal Y}'
+\vec{\mathcal Y}'^{\,{\rm T}}\bm S_\Omega\vec{\mathcal Y}
+\vec{\mathcal Y}^{\,{\rm T}}\bm M_\Omega\vec{\mathcal Y}
\right]\,,
\label{angulartransformedaction}
\ee
where the coefficient matrices are given by 
\be
\bm K_\Omega=T_\Omega^{\rm T}\bm K T_\Omega\,,\qquad
\bm G_\Omega=T_\Omega^{\rm T}\bm G T_\Omega\,,\qquad 
\bm S_\Omega=T_\Omega^{\rm T}\bm S T_\Omega+T_\Omega^{\rm T}\bm G T_\Omega'-T_\Omega'^{\,{\rm T}}\bm G T_\Omega\,,\qquad 
\bm M_\Omega=T_\Omega^{\rm T}\bm M T_\Omega+\Delta\bm M_\Omega\,,
\label{angulartransformedmatrices}
\ee
with
\be
\Delta\bm M_\Omega=T_\Omega'^{\,{\rm T}}\bm G T_\Omega'+\frac12\left(T_\Omega'^{\,{\rm T}}\bm S T_\Omega-T_\Omega^{\rm T}\bm S T_\Omega'\right)-\frac12\left(T_\Omega^{\rm T}\bm G T_\Omega'+T_\Omega'^{\,{\rm T}}\bm G T_\Omega\right)'\,.
\label{angularmasscorrection}
\ee
Here, $\bm K_\Omega$, $\bm G_\Omega$, and $\bm M_\Omega$ are symmetric, while $\bm S_\Omega$ is antisymmetric. 
The radial dependence of $T_\Omega$ generates additional contributions to both $\bm S_\Omega$ and $\bm M_\Omega$. 

Varying the action~\eqref{angulartransformedaction} with respect to $\vec{\mathcal Y}$, we obtain the perturbation equations
\be
\bm K_\Omega\ddot{\vec{\mathcal Y}}
+\left(\bm G_\Omega\vec{\mathcal Y}'\right)'
+\bm S_\Omega\vec{\mathcal Y}'
+\frac12\bm S_\Omega'\vec{\mathcal Y}
-\bm M_\Omega\vec{\mathcal Y}=0\,.
\label{angulartransformedeom}
\ee
The components of $\bm G$ have the same large-$L$ power counting as those of $\bm K$ in Eq.~\eqref{largeLexpansions}, whereas the components of $\bm S$ have a different scaling: 
\be
G_{ij}=L^{p_{ij}}\left[G_{ij}^{[0]}+\mathcal O(L^{-1})\right]\,,\qquad
S_{ij}=L^{s_{ij}}\left[S_{ij}^{[0]}+\mathcal O(L^{-1})\right]\,.
\label{angularGSexpansions}
\ee
For $i<j$, we have $s_{13}=-1$, $s_{25}=s_{45}=1$, and $s_{ij}=0$ otherwise. 
In addition to Eq.~\eqref{angularrankrelations}, the leading-order coefficients in Eq.~\eqref{angularGSexpansions} satisfy
\be
G_{11}^{[0]}=\left(\frac{u}{w}\right)^2G_{33}^{[0]}\,,\qquad
G_{13}^{[0]}=\frac{u}{w}G_{33}^{[0]}\,,\qquad
G_{15}^{[0]}=\frac{u}{w}G_{35}^{[0]}\,,\qquad
S_{12}^{[0]}=-\frac{u}{w}S_{23}^{[0]}\,,\qquad
S_{14}^{[0]}=\frac{u}{w}S_{34}^{[0]}\,.
\label{angularGSrankrelations}
\ee
The relations in Eqs.~\eqref{angularrankrelations} and \eqref{angularGSrankrelations} cancel the potentially divergent terms of order $L$ and $L^{1/2}$ in the congruence transformations of $\bm K$, $\bm G$, and $\bm M/L$. 
In particular, the off-diagonal blocks coupling the two subspaces defined in Eq.~\eqref{angularND} are of order $L^{-1/2}$ in each of these transformed matrices. 
Similarly, the relations for $\bm S$ cancel the potentially leading terms of order $L$ in $T_\Omega^{\rm T}\bm S T_\Omega$. 
Using the same relations, we find that the additional terms arising from the radial dependence of $T_\Omega$ in Eqs.~\eqref{angulartransformedmatrices} and \eqref{angularmasscorrection} are at most of order $L^{1/2}$ in $\bm S_\Omega$ and of order $L$ in $\Delta\bm M_\Omega$. 
Consequently, the transformed matrices have the following large-$L$ scaling 
\be
\bm K_\Omega=\mathcal O(1)\,,\qquad
\bm G_\Omega=\mathcal O(1)\,,\qquad
\bm S_\Omega=\mathcal O(L^{1/2})\,,\qquad
\bm M_\Omega=\mathcal O(L)\,.
\label{angularpowercounting}
\ee
We take the purely angular large-$L$ limit at a fixed regular radius in the exterior.
For derivatives acting on $\vec{\mathcal Y}$, we adopt the power counting $\partial_t=\mathcal O(L^{1/2})$ and $\partial_r=\mathcal O(1)$.
The former corresponds to finite angular propagation speeds, while the latter assumes that the characteristic length scales of radial variations do not shrink with increasing $L$.
After dividing Eq.~\eqref{angulartransformedeom} by $L$, the term $(\bm G_\Omega\vec{\mathcal Y}')'$ contributes at most at order $L^{-1}$, and the terms $\bm S_\Omega\vec{\mathcal Y}'$ and $\bm S_\Omega'\vec{\mathcal Y}/2$ contribute at most at order $L^{-1/2}$. 
The order-$L$ contributions to $\Delta\bm M_\Omega$ survive this division and enter the angular dispersion relation. 
At leading order, the perturbation equations therefore reduce to
\be
\bm K_\Omega\ddot{\vec{\mathcal Y}}-\bm M_\Omega\vec{\mathcal Y}\simeq0\,.
\label{angularprincipaleom}
\ee
Under this power counting, we can neglect the radial derivatives of the transformed amplitudes at leading order and adopt the local plane-wave solution $\vec{\mathcal Y}\simeq\vec{\mathcal Y}_0e^{i\tilde\omega t}$.
Substituting this solution into Eq.~\eqref{angularprincipaleom} and using $\tilde\omega^2=fc_\Omega^2L/r^2$, we obtain the angular dispersion relation~\eqref{angulardispersion}.\footnote{As an independent cross-check, we substituted an ansatz with radially dependent amplitudes into the perturbation equations derived from Eq.~\eqref{reducedaction}.
Applying the basis transformation in Eq.~\eqref{angulartransformation} and taking the large-$L$ limit with the same power counting, we recovered the angular dispersion relation~\eqref{angulardispersion}.
} 

We next evaluate the additional contribution $\Delta\bm M_\Omega$ in Eq.~\eqref{angularmasscorrection}. 
Since the radial dependence of $T_\Omega$ is confined to its fifth column, we have
\be
T_\Omega'=\left(\bm 0,\bm 0,\bm 0,\bm 0,L(w'\bm e_\psi-u'\bm e_V)\right)\,,
\ee
where $\bm 0$ denotes the five-dimensional zero column vector. 
Consequently, only the fifth row and column of $\Delta\bm M_\Omega$ can have nonvanishing components.
In the large-$L$ limit, we find 
\be
\lim_{L\to\infty}\frac{\Delta\bm M_\Omega}{L}
=\begin{pmatrix}
\bm 0_{2\times2}&\bm 0_{2\times3}\\
\bm 0_{3\times2}&\Delta\bm M^{(3)}
\end{pmatrix}\,,\qquad
\Delta\bm M^{(3)}=
\begin{pmatrix}
0&0&\Delta M_{13}\\
0&0&\Delta M_{23}\\
\Delta M_{13}&\Delta M_{23}&\Delta M_{33}
\end{pmatrix}\,,
\label{angularmasscorrectionlimit}
\ee
where $\bm 0_{m\times n}$ denotes the $m\times n$ zero matrix, and the potentially nonzero components of $\Delta\bm M^{(3)}$ are given by 
\be
\Delta M_{13}=-\frac{w}{2}\left(\frac{u}{w}\right)'S_{34}^{[0]}\,,\qquad
\Delta M_{23}=\frac{w}{2}\left(\frac{u}{w}\right)'S_{23}^{[0]}\,,\qquad
\Delta M_{33}=w^2\left(\frac{u}{w}\right)'
\left[G_{33}^{[0]}\left(\frac{u}{w}\right)'+S_{13}^{[0]}\right]\,. 
\label{angularDeltaM}
\ee
In deriving Eq.~\eqref{angularDeltaM}, we have used the relations in Eq.~\eqref{angularGSrankrelations}.
By Eq.~\eqref{angularGSrankrelations}, the fifth column of $T_\Omega$ lies along a null direction of the leading-order $(\psi,V)$ block of $\bm G$. 
This cancels the potentially order-$L$ contribution to the $(5,5)$ component of the last term in Eq.~\eqref{angularmasscorrection}, leaving it at most of order unity. 
The remaining components are at most of order $L^{1/2}$, so this term gives no contribution to $\Delta\bm M_\Omega/L$ in the large-$L$ limit. 
The surviving contributions in Eq.~\eqref{angularDeltaM} all contain a factor of $(u/w)'$ and can modify the angular dispersion relation wherever $(u/w)'\neq0$. 

Combining these results, we find that both $\bm K_\Omega$ and $\bm M_\Omega/L$ become block diagonal in the large-$L$ limit,
\be
\lim_{L\to\infty}\bm K_\Omega
=\begin{pmatrix}
\bm K^{(2)}&\bm 0_{2\times3}\\
\bm 0_{3\times2}&\bm K^{(3)}
\end{pmatrix}\,,\qquad
\lim_{L\to\infty}\frac{\bm M_\Omega}{L}
=\begin{pmatrix}
\bm M^{(2)}&\bm 0_{2\times3}\\
\bm 0_{3\times2}&\bm M^{(3)}
\end{pmatrix}\,.
\label{angularKlimit}
\ee
The angular dispersion relation therefore factorizes as shown in Eqs.~\eqref{angularfactorization} and \eqref{angularpolynomials}.
The effective matrices are explicitly given by
\begin{align}
{\bm K}^{(2)}&=\begin{pmatrix}K_{33}^{[0]}&K_{35}^{[0]}\\ K_{35}^{[0]}&K_{55}^{[0]}\end{pmatrix}\,,\qquad 
{\bm K}^{(3)}=\begin{pmatrix}
K_{44}^{[0]}&0&-uK_{34}^{[0]}\\
0&K_{22}^{[0]}&wK_{12}^{[0]}-uK_{23}^{[0]}\\
-uK_{34}^{[0]}&wK_{12}^{[0]}-uK_{23}^{[0]}&w^2K_{11}^{[1]}-2uwK_{13}^{[1]}+u^2K_{33}^{[1]}
\end{pmatrix}\,,\nonumber\\
{\bm M}^{(2)}&=\begin{pmatrix}M_{33}^{[0]}&M_{35}^{[0]}\\ M_{35}^{[0]}&M_{55}^{[0]}\end{pmatrix}\,,\notag\\
{\bm M}^{(3)}&=\begin{pmatrix}
M_{44}^{[0]}&M_{24}^{[0]}&wM_{14}^{[0]}-uM_{34}^{[0]}+\Delta M_{13}\\
M_{24}^{[0]}&M_{22}^{[0]}&wM_{12}^{[0]}-uM_{23}^{[0]}+\Delta M_{23}\\
wM_{14}^{[0]}-uM_{34}^{[0]}+\Delta M_{13}
&wM_{12}^{[0]}-uM_{23}^{[0]}+\Delta M_{23}
&w^2M_{11}^{[1]}-2uwM_{13}^{[1]}+u^2M_{33}^{[1]}+\Delta M_{33}
\end{pmatrix}\,.
\label{angularprincipalmatrices}
\end{align}
The coefficients entering the kinetic blocks in Eq.~\eqref{angularprincipalmatrices} are 
\begin{align}
K_{11}^{[1]}={}&\frac{f^2hb_4^3}{8a_4^3}\left[4a_4'-v_6A_0'+\frac{2fPm_{16}}{r^2}-2a_4\left(\frac{f'}{f}+\frac{h'}{h}+\frac{b_4'}{b_4}-\frac2r\right)\right]\,,\nonumber\\
K_{12}^{[0]}={}&\frac{b_3}{b_4}\mathcal K_1-\frac{rb_4}{\phi'}\left(\frac{2\phi''}{\phi'}+\frac{f'}{f}\right)+\frac{fb_4}{2a_4\phi'}\left[b_4\left(\frac2r-\frac{f'}{f}+\frac{2\phi''}{\phi'}\right)-\frac{2Pm_{16}}r-b_4'\right]
+\frac{fb_4^2}{a_4^2\phi'}\left(a_4'+\frac{fPm_{16}}{2r^2}-rfh\alpha_7\right)\,,\nonumber\\
K_{13}^{[1]}={}&-\frac{v_1b_4^2fhA_0'}{2a_4^2}\,,\quad
K_{22}^{[0]}=e_1+\frac{2hc_1a_6}{a_4}\,,\quad
K_{23}^{[0]}=v_1\left(\frac{hc_1A_0'}{a_4}+\frac{v_6b_3\mathcal K_1}{2v_{10}b_4^2}\right)\,,\quad
K_{33}^{[0]}=\frac{2a_4v_1^2\mathcal K_1}{fb_4^2v_{10}}\,,\nonumber\\
K_{33}^{[1]}={}&-\frac{P^2v_1^2}{\alpha_6r^4}\,,\quad
K_{34}^{[0]}=-\frac{Pa_4v_1}{2f\alpha_6r^2}\,,\quad
K_{35}^{[0]}=-\frac{v_1m_{16}v_6\mathcal K_1}{2b_4^2v_{10}}\,,\quad
K_{44}^{[0]}=-\frac{a_4^2}{4f^2\alpha_6}\,,\quad 
K_{55}^{[0]}=v_9+\frac{m_{16}^2}{b_4^2}\mathcal K_1\,.
\label{angularKcoefficients}
\end{align}
For the $M$-sector coefficients, we introduce 
\begin{align}
&\mathfrak m_2\equiv2c_5v_1+\left(v_1A_0'+\frac12\phi'v_4\right)v_6\,,\quad 
\mathfrak m_3\equiv-\frac12v_1v_6A_0'+a_4v_1'\,,\quad 
\mathfrak m_4\equiv\phi'v_4+2v_1A_0'\,,\quad 
\mathfrak m_5\equiv v_6a_6+v_{13}a_4\,,\nonumber\\
&{\cal A}_\Omega\equiv a_4v_6\left(\frac{f'}f+\frac{b_4'}{b_4}\right)-\frac{A_0'\Delta_V}{4f}\,,\quad 
{\cal B}_\Omega\equiv \mathfrak m_5-2m_{19}m_{16}f\,,\quad 
\Gamma_\Omega\equiv2m_{19}+\frac{m_{16}{\cal B}_\Omega}{\Xi}\,,\quad 
\widehat{M}_{22}\equiv e_4+\frac{a_6d_2}{a_4}-\frac{\mathfrak m_5^2}{4a_4^2v_9}\,.
\label{angularauxdefs}
\end{align}
The independent mass-sector coefficients required in Eq.~\eqref{angularprincipalmatrices} are
\begin{align}
M_{11}^{[1]}=&{}\frac{f^2b_4^2}{8a_4^3}\Bigg[\frac{{\cal A}_\Omega^2}{\Xi}+2a_4d_4-4fm_{17}^2+\frac{h\left[2a_4\mathfrak m_2+(2ra_4-fb_4)v_6^2\right]}{a_4v_1}
\left\{a_4\left(\frac{f'}f+\frac{b_4'}{b_4}\right)-a_4'+a_9-\frac12A_0'v_6\right\}\Bigg]\nonumber\\
&-\frac1{16}\left[\frac{f^2b_4^2h}{a_4^3v_1}\left\{2a_4\mathfrak m_2+(2ra_4-fb_4)v_6^2\right\}\right]'
-\frac18\left(\frac{f^2b_4^2v_6{\cal A}_\Omega}{a_4^2\Xi}\right)'\,,\nonumber\\
M_{12}^{[0]}=&{}\frac{fb_4}{8a_4^3v_1}\Bigg[-ha_6\left\{2a_4\mathfrak m_2+(2ra_4-fb_4)v_6^2\right\}
+a_4^2v_5v_6-2a_4^2v_1d_3+8a_4fm_{17}m_{19}v_1-\frac{2a_4v_1{\cal B}_\Omega{\cal A}_\Omega}{\Xi}\Bigg]\nonumber\\
&+\frac{fb_4}{4a_4}\left[d_2'+d_2\left(-\frac{a_9}{a_4}+\frac{A_0'v_6}{2a_4}\right)\right]
+\frac18\left(\frac{fb_4v_6{\cal B}_\Omega}{a_4\Xi}\right)'
-\frac1{16}\left[\frac{fb_4v_6}{a_4v_1}\left(v_4+\frac{v_6c_1fh}{a_4}\right)\right]'\,,\nonumber\\
M_{13}^{[1]}=&{}-\frac{v_1}{4}\left(\frac{fb_4{\cal A}_\Omega}{a_4\Xi}\right)'
+\frac{fb_4{\cal A}_\Omega}{4a_4\Xi}\left(v_1'-\frac{A_0'v_1v_6}{a_4}\right)
-\frac14\left(\frac{fb_4v_6\mathfrak m_3}{a_4\Xi}\right)' -\frac18\left[\frac{fb_4h}{a_4^2}\left\{a_4\mathfrak m_4+(2ra_4-fb_4)v_6\right\}\right]'\nonumber\\
&\hspace{-.15cm}
+\frac{fb_4h}{8a_4^3}\Bigg[-A_0'\left\{2a_4\mathfrak m_2+(2ra_4-fb_4)v_6^2\right\}+2\left\{a_4\mathfrak m_4+(2ra_4-fb_4)v_6\right\}
\left\{a_4\left(\frac{f'}f+\frac{b_4'}{b_4}\right)-a_4'+a_9-\frac12A_0'v_6\right\}\Bigg]\,,\nonumber\\
M_{14}^{[0]}=&{}\frac18\left(\frac{fb_4m_{16}v_6}{\Xi}\right)'-\frac{fb_4}{8a_4}\left(\frac{2m_{16}{\cal A}_\Omega}{\Xi}+\frac{Pv_6}{r^2}\right)\,,\qquad 
M_{22}^{[0]}={}\widehat{M}_{22}+\frac{f\Xi\Gamma_\Omega^2}{4a_4^2v_9}\,,\qquad 
M_{24}^{[0]}=\frac12\Gamma_\Omega\,,\notag\\
M_{23}^{[0]}=&{}\frac12v_5+\frac{v_1A_0'd_2}{2a_4}-\frac{ha_6}{2a_4}\left[\mathfrak m_4+\frac{(-b_4f+2ra_4)v_6}{a_4}\right]-\frac14\left(v_4+\frac{v_6c_1fh}{a_4}\right)'+\frac12\left(\frac{v_1{\cal B}_\Omega}{\Xi}\right)'-\frac{\mathfrak m_3{\cal B}_\Omega}{a_4\Xi}\,,\nonumber\\
M_{33}^{[0]}=&{}-v_1\,,\qquad 
M_{33}^{[1]}=-2v_1\left(\frac{\mathfrak m_3}{\Xi}\right)'
-\frac{A_0'v_1v_6\mathfrak m_3}{a_4\Xi}
-\frac{A_0'hv_1}{a_4^2}\left[a_4\mathfrak m_4+(2ra_4-fb_4)v_6\right]\,,\nonumber\\
M_{34}^{[0]}=&{}\frac12\left(\frac{a_4v_1m_{16}}{\Xi}\right)'-\frac{m_{16}\mathfrak m_3}{\Xi}\,,\qquad
M_{35}^{[0]}=\frac12m_4\,,\qquad 
M_{44}^{[0]}={}\frac{a_4^2v_9}{f\Xi}\,,\qquad
M_{55}^{[0]}=\alpha_9-\frac{\alpha_8^2}{4\alpha_7}-\frac{m_4^2}{4v_1}\,.
\label{angularMcoefficients}
\end{align}
The coefficients entering Eq.~\eqref{angularDeltaM} are given by
\begin{align}
G_{33}^{[0]}&=\frac{2wv_1}{\Xi}\,,\qquad
S_{34}^{[0]}=-\frac{wm_{16}}{\Xi}\,,\qquad
S_{23}^{[0]}=\frac{v_1{\cal B}_\Omega}{\Xi}+\frac12\left(v_4+\frac{fhc_1v_6}{a_4}\right)\,,\nonumber\\
S_{13}^{[0]}&=-\frac{fb_4}{2a_4}\left[\frac{v_1{\cal A}_\Omega-v_6\mathfrak m_3}{\Xi}-h\left\{v_1A_0'+\frac{\phi'}{2}\left(v_4+\frac{fhc_1v_6}{a_4}\right)\right\}\right]\,.
\label{angularGScoefficients}
\end{align}

We now derive the positivity of the two kinetic blocks used in Sec.~\ref{angularstabsec}, i.e., $\bm K^{(2)}>0$ and $\bm K^{(3)}>0$. 
Their positive definiteness allows us to use their inverse square roots to cast the angular dispersion relation as a symmetric eigenvalue problem. 
At finite $L$, the no-ghost conditions give $\bm K(L)>0$. 
Since $T_\Omega$ is nonsingular, each matrix $N_iD_i$ given by Eq.~\eqref{angularND} has full column rank. 
For any nonzero vector $x$, the vector $N_iD_i x$ is also nonzero, so its kinetic quadratic form is strictly positive. 
Thus, the restricted and rescaled matrices are positive definite at finite $L$, and their limits in Eq.~\eqref{angularKlimit} are positive semidefinite, giving $\bm K^{(2)}\geq0$ and $\bm K^{(3)}\geq0$. 
The definition of the auxiliary field $V$ in Eq.~\eqref{Vdef} requires $v_1\ne0$, and the regular branch has $b_4\ne0$. 
On solutions of the background equations, the strict inequality $(a_4/b_4)\Sigma<0$ also requires $\phi'\neq0$\footnote{
At a point where $\phi'=0$, the definition $b_4=2ra_4/f-hc_1\phi'$ gives $b_4=2ra_4/f$ and $\left.b_4'\right|_{\phi'=0} =\left[(2ra_4/f)'-hc_1\phi''\right]_{\phi'=0}$. 
Substituting these expressions and the coefficients in Appendix~\ref{coeffsec} into Eq.~\eqref{kineticcombdefs} gives $\left.\Sigma\right|_{\phi'=0}=-[r/(4\sqrt{fh})]\left.({\cal E}_{00}-{\cal E}_{11})\right|_{\phi'=0}$. 
The background equations~\eqref{E00back} and \eqref{E11back} therefore give $\Sigma=0$ at that point, in contradiction with $a_4\Sigma/b_4<0$.}. 
To exclude zero eigenvalues in the limit, we evaluate the determinants of both blocks in Eq.~\eqref{angularprincipalmatrices}. 
Using Eqs.~\eqref{basicKdefs}, \eqref{kineticcombdefs}, and \eqref{angularKcoefficients}, we find
\begin{equation}
\det\bm K^{(2)}=-\frac{4v_1^2\Xi}{\Delta_V}\,,\qquad
\det\bm K^{(3)}
=\frac{b_4^4h\,v_1^2}{4\phi'^2}
\frac{(a_4\Sigma/b_4)\alpha_7}{\alpha_6}\,.
\label{angularKdeterminants}
\end{equation}
In the exterior region, where $h>0$, the no-ghost conditions~\eqref{noghostconditions} give $-\Xi/\Delta_V>0$ and $(a_4\Sigma/b_4)(\alpha_7/\alpha_6)>0$. 
Hence,
\begin{equation}
\det\bm K^{(2)}>0\,,\qquad \det\bm K^{(3)}>0\,.
\label{angularKdetpositive}
\end{equation}
Both blocks are positive semidefinite, and their nonzero determinants exclude zero eigenvalues. 
It follows that both kinetic blocks are positive definite. 

With the kinetic blocks positive definite, the symmetric eigenvalue argument in Sec.~\ref{angularstabsec} reduces angular stability to $\bm M^{(2)}<0$ and $\bm M^{(3)}<0$, as stated in Eq.~\eqref{angularmatrixconditions}. 
We apply the Schur complement directly to each block. 
A real symmetric block matrix with scalar upper-left entry $a<0$, off-diagonal column $b$, and lower-right block $C$ is negative definite if and only if its Schur complement $C-bb^{\rm T}/a$ is negative definite.

For $\bm M^{(2)}$ given in Eq.~\eqref{angularprincipalmatrices}, the upper-left entry is $M_{33}^{[0]}=-v_1$, so negative definiteness requires $v_1>0$.
Then, the contribution from the off-diagonal entry cancels the explicit $m_4^2$ term in $M_{55}^{[0]}$, giving the Schur complement $M_{55}^{[0]}-(M_{35}^{[0]})^2/M_{33}^{[0]}=\alpha_9-\alpha_8^2/(4\alpha_7)$. 
Under the no-ghost condition $\alpha_7>0$, the block $\bm M^{(2)}$ is negative definite if and only if
\be
v_1>0\,,\qquad \frac14\alpha_8^2-\alpha_7\alpha_9>0\,.
\label{angularraw2}
\ee

For $\bm M^{(3)}$ given in Eq.~\eqref{angularprincipalmatrices}, the upper-left entry is $M_{44}^{[0]}=a_4^2v_9/(f\Xi)$. 
Since $f>0$ in the exterior region and $a_4\Xi<0$ by the no-ghost conditions, $M_{44}^{[0]}<0$ is equivalent to $a_4v_9>0$. 
Then, the upper-left entry of the Schur complement is $M_{22}^{[0]}-\{(M_{24}^{[0]})^2/M_{44}^{[0]}\}$. 
Equation~\eqref{angularMcoefficients} gives $(M_{24}^{[0]})^2/M_{44}^{[0]}=f\Xi\Gamma_\Omega^2/(4a_4^2v_9)$, so the subtraction cancels the term proportional to $\Gamma_\Omega^2$ in $M_{22}^{[0]}$. 
Thus, the resulting component coincides with $\widehat M_{22}$ defined in Eq.~\eqref{angularauxdefs}. 
Using the entries of $\bm M^{(3)}$ in Eq.~\eqref{angularprincipalmatrices}, we denote the off-diagonal and lower-right entries of the Schur complement by 
\begin{align}
\widehat M_{23}&\equiv wM_{12}^{[0]}-uM_{23}^{[0]}+\Delta M_{23}
-\frac{M_{24}^{[0]}\left(wM_{14}^{[0]}-uM_{34}^{[0]}+\Delta M_{13}\right)}{M_{44}^{[0]}}\,,\nonumber\\
\widehat M_{33}&\equiv w^2M_{11}^{[1]}-2uwM_{13}^{[1]}+u^2M_{33}^{[1]}+\Delta M_{33}
-\frac{\left(wM_{14}^{[0]}-uM_{34}^{[0]}+\Delta M_{13}\right)^2}{M_{44}^{[0]}}\,.
\end{align}
The corresponding Schur complement is therefore 
\begin{equation}
\begin{pmatrix}
\widehat M_{22}&\widehat M_{23}\\
\widehat M_{23}&\widehat M_{33}
\end{pmatrix}\,.
\end{equation}
For $\widehat M_{22}<0$, the Schur complement of its upper-left entry is
\begin{equation}
\overline M_{33}\equiv\widehat M_{33}-\frac{\widehat M_{23}^{2}}{\widehat M_{22}}\,.
\label{angularSchurdefs}
\end{equation}
Combining the two Schur-complement steps, we find that $\bm M^{(3)}$ is negative definite if and only if 
\begin{equation}
a_4v_9>0\,,\qquad \widehat M_{22}<0\,,\qquad \overline M_{33}<0\,.
\label{angularraw3}
\end{equation}
Equations~\eqref{angularraw2} and \eqref{angularraw3} together give the five angular stability conditions in Eq.~\eqref{angularconditions}. 

%%%%%%%%%%%%%%%%%%%%%%%%%%%%

\bibliographystyle{mybibstyle}
\bibliography{fullU1mag_references}
\end{document}